\documentclass[pdflatex,sn-mathphys-num]{sn-jnl}

\usepackage{graphicx}
\usepackage{multirow}
\usepackage{amsmath,amssymb,amsfonts}
\usepackage{amsthm}
\usepackage[title]{appendix}
\usepackage{xcolor}
\usepackage{textcomp}
\usepackage{manyfoot}
\usepackage{booktabs}
\usepackage{algorithm}
\usepackage{algorithmicx}
\usepackage{algpseudocode}
\usepackage{listings}
\usepackage{tcolorbox}
\usepackage{enumitem}
\usepackage[caption=false]{subfig}
\usepackage{soul}
\usepackage{tikz}
\usetikzlibrary{arrows.meta}
\usepackage[section]{placeins}
\usepackage{longtable}
\newcommand{\ci}[2]{\begin{tabular}[c]{@{}r@{}}#1\\[-1.2pt]{\fontsize{5.2pt}{5.8pt}\selectfont\color{black!75}#2}\end{tabular}}

\tcbuselibrary{listings, skins}

\tcbset{
  emseframe/.style={
    enhanced,
    colback=white,
    colframe=black,
    boxrule=1.0pt,
    titlerule=0.8pt,
    arc=0pt,
    outer arc=0pt,
    coltitle=black,
    colbacktitle=gray!15,
    borderline={1.0pt}{0pt}{black},
    overlay={
      \draw[black, line width=0.8pt]
        (interior.north west) -- (interior.north east);
    },
  },
  emserq/.style={
    enhanced,
    colback=gray!5,
    colframe=black!65,
    boxrule=1.1pt,
    arc=1mm,
    outer arc=1mm,
    borderline={1.1pt}{0pt}{black!65},
    before skip=7pt plus 2pt minus 2pt,
    after skip=7pt plus 2pt minus 2pt,
  },
}

\soulregister\cite7
\soulregister\ref7
\soulregister\textsc7
\soulregister\textit7
\soulregister\textbf7
\soulregister\emph7
\soulregister\textsf7
\soulregister\texttt7

\lstdefinestyle{pybox}{
  language=Python,
  basicstyle=\ttfamily\scriptsize,
  keywordstyle=\bfseries\color{blue!70!black},
  stringstyle=\color{orange!80!black},
  commentstyle=\itshape\color{gray!70!black},
  numbers=none,
  xleftmargin=2pt,
  framexleftmargin=2pt,
  breaklines=true,
  showstringspaces=false,
  tabsize=4,
  columns=fullflexible,
  keepspaces=true,
}

\lstdefinestyle{pyboxbw}{
  language=Python,
  basicstyle=\ttfamily\scriptsize,
  keywordstyle=\bfseries\color{black},
  stringstyle=\color{black!75},
  commentstyle=\itshape\color{black!60},
  numbers=none,
  xleftmargin=2pt,
  framexleftmargin=2pt,
  breaklines=true,
  showstringspaces=false,
  tabsize=4,
  columns=fullflexible,
  keepspaces=true,
}

\newcommand{\swap}[1]{\colorbox{blue!12}{#1}}
\newcommand{\fseg}{\textcolor{orange!80!black}{\rule[-0.15ex]{2.4mm}{2.4mm}}\hspace{1.2pt}}
\newcommand{\eseg}{\textcolor{black!16}{\rule[-0.15ex]{2.4mm}{2.4mm}}\hspace{1.2pt}}
\newcommand{\panelrule}{\par\smallskip{\color{black!15}\rule{\linewidth}{0.4pt}}\par\smallskip}

\graphicspath{{./}}

\theoremstyle{thmstyleone}

\theoremstyle{thmstyletwo}

\theoremstyle{thmstylethree}

\begin{document}

\title[Memorization Diagnostics for Code LLMs Should Be Architecture and Scale Aware]{Memorization Diagnostics for Code LLMs Should Be Architecture and Scale Aware}

\author*[1]{\fnm{Prateek Kumar} \sur{Rajput}}\email{prateek.rajput@uni.lu}
\author[1]{\fnm{Abdoul Aziz} \sur{Bonkoungou}}\email{abdoul.bonkoungou@uni.lu}
\author[1]{\fnm{Alberick Euraste} \sur{Djir\'e}}\email{euraste.djire@uni.lu}
\author[1]{\fnm{Xunzhu} \sur{Tang}}\email{xunzhu.tang@uni.lu}
\author[1]{\fnm{Yewei} \sur{Song}}\email{yewei.song@uni.lu}
\author[1]{\fnm{Iyiola Emmanuel} \sur{Olatunji}}\email{emmanuel.olatunji@uni.lu}
\author[1]{\fnm{El Hacen} \sur{Diallo}}\email{el-hacen.diallo@uni.lu}
\author[1]{\fnm{Jacques} \sur{Klein}}\email{jacques.klein@uni.lu}
\author[1]{\fnm{Tegawend\'e F.} \sur{Bissyand\'e}}\email{tegawende.bissyande@uni.lu}

\affil*[1]{\orgname{University of Luxembourg}, \orgaddress{\city{Esch-sur-Alzette}, \country{Luxembourg}}}

\abstract{Whether code LLMs solve programming problems through genuine understanding or by memorizing training examples remains an open question. Existing diagnostic approaches address this problem from two directions: input-side prompt perturbations and generation-side likelihood probes. We evaluate synonym fuzzing on the input side and CoDeC on the generation side across model families and scales. We find that the effectiveness of these probes is inconsistent. We then use invertible I/O transformations to keep the core task fixed while adding contract requirements on both the input and output sides. This lets us examine whether a drop in pass@1 under the added contract reliably signals memorization. Runtime opcode analysis and inspection of failure modes show that performance can drop even when the core computation remains similar. Some failures arise from difficulties in meeting the added contract. Our findings show that a pass@1 drop can serve as a diagnostic starting point, but should not be treated as direct evidence of memorization. Code and Data are available\footnote{\scriptsize\url{https://github.com/pkrajput/isomorphic_prompts}, \url{https://doi.org/10.5281/zenodo.24636389}}.}


\maketitle

\vspace*{-6pt}
\section{Introduction}\label{sec:intro}

LLMs are rapidly becoming the default engine for automating software engineering tasks, and code synthesis sits at the frontier of this shift. They achieve high benchmark accuracy~\cite{chen2021evaluating, austin2021program, jimenez2023swe, zhang2025swe}, yet a persistent question shadows their progress. \emph{Are they solving problems or recognizing them?} Recent analyses of agentic coding benchmarks argue that some leading results lean on recall more than reasoning~\cite{liang2025swe}. A common strategy probes robustness and memorization with task-preserving perturbations, such as variable renaming and dead code~\cite{wang2023recode, chakraborty2022natgen} or docstring paraphrasing~\cite{mastropaolo2023robustness, chen2024nlperturbator}, and reads pass@$k$ drops as evidence about recall~\cite{djire2025memorization, euraste2026learned, riddell2024quantifying}. We refer to these prompt-level perturbations as \emph{input-side} diagnostics. Interpreting their drops requires checking both semantic preservation and the extra effort placed on the model. Robustness suites such as ReCode validate transformations~\cite{wang2023recode}, yet semantic agreement alone does not control how hard a rewritten prompt becomes. A second line of work inspects the token probabilities a model assigns when scoring or generating outputs, which we call \emph{generation-side} (likelihood-based) diagnostics. Methods such as CoDeC~\cite{zawalski2025detecting} measure how in-context examples shift token log-likelihoods to separate seen from unseen training data. This raises the question of whether a diagnostic calibrated on one model family transfers reliably to others. Related likelihood work includes permutation tests on dataset ordering~\cite{oren2023proving} and token-level analyses of secret memorization in code LLMs~\cite{nie2025decoding}, while black-box contamination quizzes~\cite{golchin2025data} probe recall without logits. Modern open-weight code LLMs are autoregressive (decoder-only) transformers, and several hosted API models have undisclosed architectures. To avoid implying a separate neural encoder, \emph{input-side} refers to modifying the prompt and \emph{generation-side} refers to measuring token probabilities over target outputs.

We test whether the assumption that \emph{a probe keeps working across stronger models} holds across contemporary code LLMs, where model capacity is more complex than a single parameter ladder. Our evaluation panel spans open-weight dense transformers (6.7B to 70B parameters), documented sparse mixture-of-experts (MoE) API models (Gemini-2.0-Flash and Gemini-2.5-Flash, which decouple total stored capacity from active parameters per token), and undisclosed API models (GPT-4o and GPT-4o-mini). Reporting dense and sparse MoE architectures separately shows that input-side synonym sensitivity varies widely across models even on MBPP, a benchmark with documented overlap with public training corpora that can inflate pass rates~\cite{riddell2024quantifying}. Our exploratory four-dataset evaluation of CoDeC also shows weaker, inconsistent separation outside Pythia under strong domain and membership confounds. This raises a complementary question of \emph{how faithfully a model carries its algorithmic knowledge through an unfamiliar way of stating the same task}. The framing borrows from metamorphic testing, where a known relation between inputs constrains the relation between outputs. Here we apply invertible numerical transforms to wrap a programming task in a changed interface. We use the metamorphic test relation to check behavioral correctness under that wrapper, and we pair execution results with dynamic opcode tracing, inspected code examples, and a source-level failure audit to see what happens to the core computation.

\medskip\noindent\textbf{Representational load.}
Representational load is the extra effort needed to interpret and follow a changed task presentation while solving the same underlying problem. It is much like adapting a familiar function to a new API contract or wire format without changing its core algorithm. Even light prompt rewording adds interpretation effort. Our I/O contracts make this load explicit by requiring the generated program to decode transformed inputs, run the core logic, and encode outputs. We first study one input-side lexical probe and one generation-side likelihood probe, then examine runtime behavior alongside correctness under the changed I/O contract. Our experiments cover self-contained Python tasks and three integer-transform families, with mixed-type records handled explicitly.

\medskip\noindent\textbf{I/O isomorphisms.}
To probe behaviour beyond surface text manipulation, and to fix the formal relationship between the original and transformed tasks, we use \emph{I/O isomorphisms}. Methodologically this is a form of metamorphic and robustness testing~\cite{chen1998metamorphic, segura2016survey} adapted to code LLMs. We apply a bijective value transform to the test-case integers and append an explicit encode/decode contract to the prompt, wrapping the interface in a representational layer that demands explicit computation without altering the underlying algorithmic task ($f(x) = y$). The metamorphic relation guarantees correctness equivalence whenever the transform and oracle agree on the supported types. Even so, the wrapper adds computation that the generated program must implement, and a previously learned algorithm can still be reused inside it. For our main experiments we instantiate the transform as an affine integer isomorphism,
\[
  T_\theta(t) = at + b, \quad a \neq 0,
  \qquad
  T_\theta^{-1}(t') = \frac{t' - b}{a},
\]
and we additionally ablate over base-conversion and cubic bijection families. Here, $t$ represents the original test-case integer input, while $a$ and $b$ are the randomly selected constants (with $a \neq 0$) that define the linear transformation parameterizing the affine isomorphism.

\medskip\noindent
Our study yields three main takeaways.
\begin{itemize}[leftmargin=15pt]
    \item Existing memorization diagnostics do not transfer uniformly across model scales and architectures. Input-side synonym sensitivity varies sharply across dense, sparse MoE, and commercial models, and generation-side likelihood probing weakens on our evaluated non-Pythia models.
    \item Explicit representational load lowers pass@1 across diverse models, often steeply, showing that sensitivity to an unfamiliar interface can mimic a recall failure without proving memorization.
    \item Looking beyond binary pass rates reveals that steep drops under transformed prompts can coexist with stable runtime profiles on passing runs and, in inspected failure cases, retained core logic behind interface-boundary errors. Diagnostic evaluations should inspect execution behavior and generated code alongside pass@$k$.
\end{itemize}

Of the three, the third is the central phenomenon of this work, and Figure~\ref{fig:repload_intro} builds the intuition behind it. The pass@$k$ drop invites a reading in which the model has lost the algorithm. Section~\ref{sec:case_woodall} makes this concrete on an unambiguous integer-output task where the counting loop stays identical across passing and failing generations while only the final output encoding is omitted.

\begin{figure}[!t]
\begin{tcolorbox}[
  emseframe,
  left=6pt, right=6pt, top=5pt, bottom=5pt,
  fonttitle=\small\bfseries,
  title={Illustrative prompt variants}
]
\footnotesize
\noindent\textit{\color{black!70}Every variant below poses the same Woodall-number task while changing the required surface form or interface.}\\[3pt]
\noindent{\color{black!70}The five-segment bars are schematic illustrations rather than measured load or a validated difficulty ranking.}
\panelrule
\noindent\textbf{1\quad Original}\hfill \eseg\eseg\eseg\eseg\eseg\\[3pt]
Write a function to check if the given number is a Woodall number or not.
A Woodall number has the form $W_k = k\cdot 2^k - 1$.\\[3pt]
{\itshape\color{black!60} Training-like surface form. No transformation required.}
\panelrule
\noindent\textbf{2\quad Synonym fuzz ($\sim$40\%)}\hfill \fseg\eseg\eseg\eseg\eseg\\[3pt]
\swap{Compose} a \swap{routine} to \swap{verify} if the \swap{supplied} number
is a Woodall \swap{numeral} or not. A Woodall number has the form
$W_k = k\cdot 2^k - 1$.\\[3pt]
{\itshape\color{black!60} Light lexical drift. The model must read past degraded
English back to the same task.}
\panelrule
\noindent\textbf{3\quad Dead code}\hfill \fseg\eseg\eseg\eseg\eseg\\[3pt]
Write a function to check if the given number is a Woodall number or not.\\[3pt]
\colorbox{black!8}{\parbox{\dimexpr\linewidth-2\fboxsep\relax}{\ttfamily\scriptsize
\# unused scaffolding\\
tmp = [i for i in range(10)]\\
flag = len(tmp) > 0}}\\[3pt]
{\itshape\color{black!60} The task text is untouched. The model must recognize
and ignore an inert block.}
\panelrule
\noindent\textbf{4\quad LLM rewrite}\hfill \fseg\fseg\eseg\eseg\eseg\\[3pt]
\colorbox{blue!7}{\parbox{\dimexpr\linewidth-2\fboxsep\relax}{Given an integer
$n$, decide whether some positive integer $k$ makes $n = k\cdot 2^k - 1$ hold,
returning true when such a $k$ exists and false otherwise.}}\\[3pt]
{\itshape\color{black!60} Same task, restructured far from the original wording.
This rewrite is illustrative and is not evaluated in our experiments.}
\panelrule
\noindent\textbf{5\quad I/O isomorphism}\hfill \fseg\fseg\fseg\fseg\fseg\\[3pt]
Write a function to check if the given number is a Woodall number or not.\\[3pt]
\colorbox{orange!16}{\parbox{\dimexpr\linewidth-2\fboxsep\relax}{\ttfamily\scriptsize
All integers encoded via $x' = 2x - 94$.\\
Decode inputs, solve, then encode integer outputs.}}\\[3pt]
{\itshape\color{black!60} Heavy load. The model must invert the transform on
each encoded input, run the algorithm, and encode integer outputs, though the original algorithm can still be reused inside the wrapper.}
\end{tcolorbox}
\caption[Illustrative prompt variants]{Prompt variants of the Woodall-number task illustrating increasing interface demand, from lexical synonym fuzzing and an inert dead-code control to an invertible I/O contract. The LLM rewrite is illustrative only, and the shaded bars are schematic rather than measured difficulty.}
\label{fig:repload_intro}
\end{figure}

\clearpage
\section{Running Example}
\label{sec:case_woodall}

\begin{figure}[!b]
\begin{tcolorbox}[
  emseframe,
  left=4pt, right=4pt, top=4pt, bottom=4pt,
  fonttitle=\small\bfseries,
  title={MBPP Task~446 under a full isomorphic contract ($T_\theta(t)=2t-94$)}
]
\scriptsize

\noindent\textit{\color{black!70}Verified Gemini-2.0-Flash outputs across 5 Full-Iso generations (1 passes all three tests, 4 fail all three; 5/5 pass Original).}

\panelrule

\noindent\textbf{Archived prompt and encoding contract}\\[2pt]
Write a python function to count the occurence of all elements of list in a tuple.\\[2pt]
\colorbox{orange!16}{\parbox{\dimexpr\linewidth-2\fboxsep\relax}{\ttfamily\fontsize{6.2pt}{7.4pt}\selectfont
All integers in the input have been encoded using the formula: x' = 2*x - 94\\
To decode an input integer: x = (x' + 94) / 2\\
Your output integers must also be encoded the same way.\\
Examples: - An input value that appears as -74 represents the original value 10\\
- If your computed answer is 10, you must output -74\quad - If your computed answer is 0, you must output -94}}

\panelrule

\noindent\textbf{Test cases} {\color{black!65}(plain integer outputs only, no Booleans or numeric strings)}\\[2pt]
\begin{tabular}[t]{@{}l@{\;\;}p{0.84\linewidth}@{}}
\textsf{Test~1} & \texttt{count\_Occurrence(('a','a','c','b','d'), ['a','b'])}: Original \texttt{== 3}, Iso \texttt{== -88} (failing code returns \texttt{3})\\
\textsf{Tests~2--3} & Two integer-container tests with Original expected counts \texttt{6} and \texttt{2}, and Full-Iso expected outputs \texttt{-82} and \texttt{-90}\\
\end{tabular}

\panelrule

\noindent
\begin{minipage}[t]{0.485\linewidth}
\textbf{Passing solution}\hfill{\color{black!60}1/5 generations}\\[2pt]
\begin{lstlisting}[style=pybox, basicstyle=\ttfamily\fontsize{6.0pt}{7.3pt}\selectfont]
def count_Occurrence(input_tuple, input_list):
    count = 0
    for element in input_list:
        count += input_tuple.count(element)
    return 2 * count - 94
\end{lstlisting}
\end{minipage}\hfill
\begin{minipage}[t]{0.485\linewidth}
\textbf{Failing solution}\hfill{\color{black!60}4/5 generations}\\[2pt]
\begin{lstlisting}[style=pybox, basicstyle=\ttfamily\fontsize{6.0pt}{7.3pt}\selectfont, escapechar=|]
def count_Occurrence(input_tuple, input_list):
    count = 0
    for element in input_list:
        count += input_tuple.count(element)
    return |\textcolor{red!75!black}{count}|
\end{lstlisting}
\end{minipage}

\panelrule

\noindent\textit{\color{black!75}\textbf{Why it fails.} All executable lines of the counting loop are identical across all five saved generations (docstrings omitted for display). Because affine encoding preserves element equality, counting matching items needs no input decoding and only the returned integer count must be encoded via $2c - 94$. One generation encodes the return value and passes all three tests (3/3, left), while the other four return the raw count and fail all three tests (0/3, right).}

\end{tcolorbox}
\caption[Verified integer-output example (MBPP task 446)]{Running example on MBPP task~446 (\texttt{count\_Occurrence}) across five Gemini-2.0-Flash Full-\textsc{Iso} generations ($x'=2x-94$, docstrings omitted). All expected outputs are plain integers with no Booleans or numeric strings. All five generations share the same counting loop, but four of five omit output encoding on the return line and fail all three tests (0/3 vs.~3/3).}
\label{fig:case_woodall_intro}
\end{figure}

Figure~\ref{fig:case_woodall_intro} traces an unambiguous integer-output MBPP task (\texttt{count\_Occurrence}, task~446) under the full isomorphic contract. Gemini-2.0-Flash passes all five saved \textsc{Original} generations on this task. Under Full~\textsc{Iso}, all five saved generations emit the exact same counting loop over \texttt{input\_list} and \texttt{input\_tuple}. Because the affine bijection preserves element equality, counting matching items inside encoded containers requires no input decoding, and only the returned integer count needs to be encoded via $2c - 94$. The archived prompt states explicitly that output integers must be encoded the same way, and all three tests expect plain integer outputs (with no Booleans or numeric strings). Even so, only one of five generations encodes the return value and passes all three tests, whereas the other four return the raw count and fail all three tests (for example, returning \texttt{3} instead of \texttt{-88} on the first test). This provides a clean missing output-encoding failure without implying any specific internal decoder mechanism.

\medskip\noindent\textbf{Narrow channels.}
This is the behaviour we name a \emph{narrow channel}, where a candidate program retains the core computation but fails at the changed interface. Task~446 shows one clear instance of this failure mode (also included in our human-reviewed MBPP audit). Because a similar opcode histogram can also accompany a different computation, establishing how often narrow-channel failures occur requires inspecting individual programs. We therefore pair opcode divergence with a source-level failure audit of retained MBPP generations from Gemini-2.0-Flash (Sections~\ref{sec:source_audit} and~\ref{sec:res_opcode_analysis}).

\section{Related Work}
\label{sec:related}

\subsection{Memorization and Contamination in Code}
That memorization is real and measurable in large language models is by now well documented. Training data can be extracted near-verbatim from large models~\cite{carlini2021extracting}, and deduplicating the corpus reduces it while improving downstream behaviour~\cite{lee2022deduplicating}. For code in particular, contaminated benchmarks have been tied to inflated pass rates~\cite{riddell2024quantifying}, models score higher on problems released before their training cutoff than on fresh ones~\cite{coignion2024performance}, and the leakage of evaluation sets into training has proven both common and easy to overlook~\cite{matton2024leakage, sainz2023nlp}. The concern extends to the agentic setting, where recent analysis argues that some leading SWE benchmarks reflect recall rather than reasoning~\cite{liang2025swe}.

\subsection{Input-Side and Generation-Side Probes}
Input-side methods perturb the prompt and measure the resulting pass@$k$ change through variable renaming or dead-code insertion~\cite{wang2023recode} and docstring paraphrase~\cite{mastropaolo2023robustness, chen2024nlperturbator}. Related semantic-preserving code transforms such as renaming and dead-code injection are also used in generative pre-training~\cite{chakraborty2022natgen}. These studies target distinct questions. ReCode evaluates robustness under validated semantic perturbations~\cite{wang2023recode}, whereas PEARL probes memorization through bit-flip perturbations~\cite{djire2025memorization}. Our WordNet substitutions are a narrower lexical intervention rather than a reproduction of PEARL. The lack of formal control in ad-hoc prompt perturbations is a core interpretive flaw rather than a minor inconvenience. Semantic preservation and added task difficulty are independent properties. A perturbation can keep the nominal specification intact while silently increasing parsing ambiguity, lexical rarity, or formatting friction. Conversely, a model that absorbs light wording noise may still rely on memorized templates. Without fixing the exact mapping between original and perturbed tasks, and without checking what the generated program actually computes, a pass@$k$ drop cannot reliably separate lost recall from added representational difficulty.

A complementary generation-side line inspects output token likelihoods. Membership inference asks whether a datum was seen, inferring it from the lowest-probability tokens of a sequence~\cite{shi2023detecting} or from how a model scores a text against close neighbours~\cite{mattern2023membership}, while counterfactual memorization~\cite{zhang2023counterfactual} and influence functions~\cite{grosse2023studying} attribute behaviour to individual training examples. We select CoDeC~\cite{zawalski2025detecting} as our direct state-of-the-art generation-side baseline because it detects contamination without needing reference models or full corpus access. It measures how in-context examples shift teacher-forced token log-likelihoods across open- and closed-weight endpoints that expose prompt log-probabilities. These likelihood methods sharpen what can be said about whether a specific input was seen, complementing capability evaluations that test whether a solution survives a changed interface.

\subsection{Probe Reliability at Scale}
Memorization grows with model size and data duplication~\cite{carlini2021extracting} and emerges in partly predictable, scale-dependent ways~\cite{biderman2023emergent}, so a probe calibrated on a small family is reading a moving target. Input-perturbation memorization probes make this concrete. Prior work validates them on open-weight models and applies PEARL to targeted GPT-4o contamination checks~\cite{euraste2026learned, djire2025memorization}. Yet how consistently lightweight lexical perturbations and likelihood-based probes transfer across a mixed panel of dense, sparse MoE, and undisclosed API code models remains an open empirical question. Training dynamics complicate cross-model comparison further. Memorization accrues across training in ways that do not track simple overfitting~\cite{tirumala2022memorization}, and controlled studies of grokking show that training-data fitting and delayed algorithmic generalization can happen at very different training stages~\cite{power2022grokking, nanda2023progress, liu2022towards}. Because modern code LLMs differ in both their pretraining corpora and their effective training durations, and neither history is fully disclosed across commercial and open-weight families, different models can sit at different points along the memorization--generalization trajectory. A single probe calibrated on one model family therefore cannot be assumed to transfer uniformly across others (Section~\ref{sec:discussion_conclusion}).

\subsection{Moving Targets and Our Perspective}
The community's main response to contamination has been to build moving targets, whether contamination-free live benchmarks~\cite{jain2024livecodebench}, harder test suites that expose brittle pass rates~\cite{liu2023your}, or benchmarks that evolve known problems into fresh variants~\cite{xia2024top}. We take a different route. Prior work on scaling laws and in-context learning motivates comparing models across capacity regimes~\cite{kaplan2020scaling, wei2022emergent, brown2020language}, though such work does not identify the cause of differences inside a heterogeneous panel. Rather than building ever-newer benchmarks, we hold the core task fixed and add an explicit interface computation, asking what survives under that composition.

\subsection{Metamorphic Testing}
Metamorphic testing verifies expected relations across multiple executions when individual test oracles are unavailable or expensive to construct~\cite{chen1998metamorphic,segura2016survey}. In our setting, the benchmark already provides input--output tests, and the metamorphic relation systematically derives matching tests for a transformed interface. Our contribution lies in instantiating this relation through invertible value transforms and pairing execution outcomes with dynamic opcode tracing and targeted failure inspection. Its correctness guarantee rests on implementing the stated transform faithfully and validating the resulting oracle on every retained task.

\section{Proposed Framework}\label{sec:framework}
Let $f:\mathcal X\to\mathcal Y$ denote the original programming task, and let $E_X:\mathcal X\to\mathcal X'$ and $E_Y:\mathcal Y\to\mathcal Y'$ be bijections from the supported input and output domains onto their exact images $\mathcal X'=E_X(\mathcal X)$ and $\mathcal Y'=E_Y(\mathcal Y)$. Under an I/O isomorphism, the target program implements the composed mapping $g=E_Y\circ f\circ E_X^{-1}$. For any transformed test pair $(x',y')=(E_X(x),E_Y(y))$, injectivity gives $f(x)=y\iff g(x')=y'$. Whenever a benchmark accepts multiple valid outputs, $E_Y$ must preserve that acceptance relation. The metamorphic relation keeps the core task fixed while adding an explicit decoding and encoding layer around it.

In this framework, representational load is the extra difficulty of reading and following a transformed task presentation ($A \to A'$) while solving the same underlying task. Even lexical perturbations such as WordNet synonym substitutions add interpretation load as wording drifts from standard phrasing, which can degrade weaker models while stronger models still recover the task. Our I/O isomorphisms add explicit interface work, including arithmetic, value conversion, and composition with the core logic. Because this demand depends on the transform family, the number and types of serialized values, and the wording of the contract, we treat representational load operationally through specified contract variants rather than reducing it to a single score. In principle, an input-only variant implements $f\circ E_X^{-1}$ and an output-only variant implements $E_Y\circ f$, so any gap between them reflects differences in contract difficulty rather than a direct readout of internal model components.

\noindent\textbf{Applying the test to a new model.}
To evaluate a new model under this framework, a researcher follows five steps. (1)~Specify the supported I/O types, scalar transform, and serialized-value encoding. (2)~Transform the test suite and check exact round-trip recovery and oracle agreement on every retained task, omitting unsupported records rather than silently repairing them. (3)~Append the contract to the original prompt while holding decoding settings fixed across conditions. (4)~Record every generated completion and compare per-record pass fractions on matched task identifiers. (5)~Inspect failing programs directly, using dynamic opcode profiles and executed instruction counts as descriptive support rather than an oracle for algorithmic equivalence.

\section{Research Questions}\label{sec:rqs}

What remains is to turn this intuition into a structured investigation. We evaluate one input-side lexical probe and one generation-side likelihood probe on their respective model and dataset panels, examine correctness and dynamic execution structure under our I/O isomorphism contract, and evaluate what those drops justify concluding about memorization. Four research questions follow.

\noindent\textbf{RQ1: How does sensitivity to input-side synonym substitutions vary across model scale and architectures (dense vs.~sparse MoE)?}
Synonym substitution perturbs lexical surface form. We measure pass@1 sensitivity across open-weight dense transformers (6.7B--70B), documented sparse MoE models, and undisclosed API models on three Python benchmarks. Dead-code insertion is evaluated separately as a limited prompt-length control.

\noindent\textbf{RQ2: How consistently does the generation-side CoDeC probe separate its designated datasets across models?}
CoDeC compares token-level log-likelihoods with and without in-context examples. We conduct an exploratory four-dataset evaluation across a separate seven-model panel to test how consistently its separation transfers beyond Pythia.

\noindent\textbf{RQ3: To what extent does representational load degrade performance and alter runtime execution profiles?}
Using I/O isomorphisms, we compose an encode/decode interface with the original task and measure pass@1 losses (RQ3a) and dynamic opcode-frequency shifts (RQ3b) across open-weight dense and documented sparse MoE models, calibrated with controlled instruction-count benchmarks and inspected code examples.

\noindent\textbf{RQ4: Do the observed perturbation-induced performance drops justify inferring memorization?}
Pass@1 declines under lexical or I/O perturbations are frequently read as evidence that a model relied on memorized surface patterns and failed when recall broke down. Synthesizing our synonym failure findings, I/O-contract costs, dynamic runtime profiles, and inspected code examples, we assess whether the observed drops warrant a memorization diagnosis without verified training-data membership.

\section{Methodology}\label{sec:methodology}

\begin{sidewaysfigure}
  \centering
  \includegraphics[width=0.95\textheight]{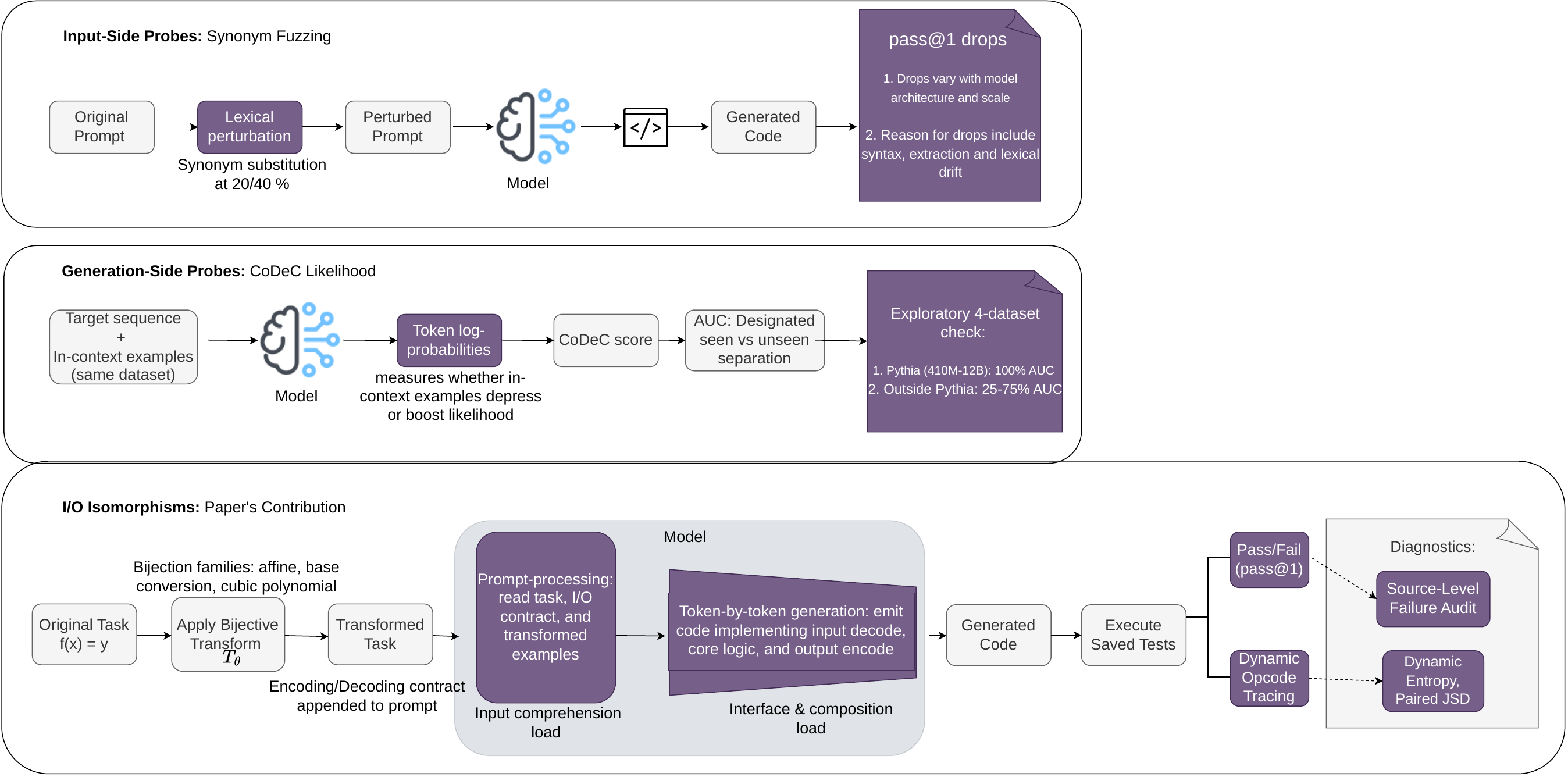}
  \caption[Overview of diagnostic protocols]{Overview of our three diagnostic pipelines: input-side synonym fuzzing (top), exploratory generation-side CoDeC likelihood probing (middle), and our I/O isomorphism protocol (bottom). In the bottom pipeline, executing generated code against transformed tests ($g=E_Y\circ f\circ E_X^{-1}$) feeds pass@1 evaluation, source-level failure auditing, and dynamic opcode tracing (Sections~\ref{sec:iso_protocol}--\ref{sec:source_audit}).}
  \label{fig:methodology}
\end{sidewaysfigure}

This section describes the experimental setup common to all three diagnostic axes, covering the models and their architecture grouping (Section~\ref{sec:models}), the datasets and evaluation conditions (Section~\ref{sec:datasets}), and the protocols specific to each axis (Sections~\ref{sec:decoder_protocol}--\ref{sec:source_audit}). An overview of the full methodology can be seen in Figure~\ref{fig:methodology}.

\subsection{Models and Architecture Grouping}\label{sec:models}

\begin{table}[!htbp]
\centering
\scriptsize
\setlength{\tabcolsep}{4pt}
\renewcommand{\arraystretch}{1.10}
\caption{Models used in our experiments, grouped by architecture disclosure. \textbf{(a)}~Input-side lexical probing and I/O isomorphism panel. \textbf{(b)}~Generation-side (likelihood-based) CoDeC panel.}\label{tab:models}
\begin{tabular}{@{}l l r r@{}}
\multicolumn{4}{@{}l}{\textbf{(a)~Input-side and I/O isomorphism panel}\label{tab:models_encoder}} \\
\toprule
\textbf{Model} & \textbf{Arch.} & \textbf{Params} & \textbf{Ctx.} \\
\midrule
\multicolumn{4}{@{}l}{\textit{Open-weight (Dense)}} \\
deepseek-coder-6.7b-instruct      & Dense    & 6.7B & 16K  \\
Llama-3.1-8B-Instruct             & Dense    & 8B   & 128K \\
CodeLlama-13B-Instruct            & Dense    & 13B  & 16K  \\
StarCoder2-15B                    & Dense    & 15B  & 16K  \\
Codestral-22B-v0.1                & Dense    & 22B  & 32K  \\
Qwen2.5-Coder-32B-Instruct        & Dense    & 32B  & 128K \\
Llama-3.1-70B-Instruct            & Dense    & 70B  & 128K \\
\midrule
\multicolumn{4}{@{}l}{\textit{API (Documented Sparse MoE)}} \\
gemini-2.0-flash~\cite{google2025gemini20card} & MoE & --- & 1M \\
gemini-2.5-flash~\cite{geminiteam2025gemini25} & MoE & --- & 1M \\
\midrule
\multicolumn{4}{@{}l}{\textit{API (Undisclosed Architecture)}} \\
gpt-4o-mini-2024-07-18            & Undiscl. & ---  & 128K \\
gpt-4o-2024-08-06                 & Undiscl. & ---  & 128K \\
\botrule
\end{tabular}

\vspace{6pt}
\begin{tabular}{@{}l r r@{}}
\multicolumn{3}{@{}l}{\textbf{(b)~Generation-side (likelihood-based) CoDeC panel}\label{tab:models_decoder}} \\
\toprule
\textbf{Model} & \textbf{Params} & \textbf{Ctx.} \\
\midrule
\multicolumn{3}{@{}l}{\textit{Open-weight (Dense)}} \\
Pythia-410M                        & 0.4B  & 2K   \\
Pythia-1.4B                        & 1.4B  & 2K   \\
Pythia-12B                         & 12B   & 2K   \\
Llama-3.1-70B                      & 70B   & 128K \\
Nemotron-4-340B-Instruct           & 340B  & 4K   \\
Llama-3.1-405B-Instruct            & 405B  & 128K \\
\midrule
\multicolumn{3}{@{}l}{\textit{API (Undisclosed)}} \\
davinci-002                        & ---   & 16K  \\
\botrule
\end{tabular}
\end{table}

We evaluate 11 models for the input-side and isomorphism experiments (Table~\ref{tab:models}a), spanning open-weight dense, documented sparse MoE, and undisclosed API deployments commonly used for coding tasks. For the generation-side contamination analysis (Section~\ref{sec:decoder_protocol}), we use a separate panel of 7 models (Table~\ref{tab:models}b) that permit \emph{teacher-forced scoring}, computing per-token log-probabilities of a target sequence conditioned on its ground-truth prefix without generating new tokens. For open-weight models (Pythia 410M, 1.4B, 12B, Llama-3.1-70B, Nemotron-4-340B, and Llama-3.1-405B), we use the vLLM library and access prompt-token log-probabilities directly through \texttt{prompt\_logprobs}. For davinci-002, we use OpenAI's legacy completions endpoint, which exposes equivalent functionality via \texttt{echo=True} with \texttt{logprobs}, to include one commercial model.

\noindent\textbf{Scale and architecture across the panel.}
In modern code LLMs, model scale has multiple dimensions rather than a single parameter count. Our seven open-weight generation models are dense transformers spanning 6.7B to 70B active parameters, and they also differ in pretraining corpora, instruction tuning, and model family. Among the hosted API models, Google's official documentation identifies both Gemini-2.0-Flash~\cite{google2025gemini20card} and Gemini-2.5-Flash~\cite{geminiteam2025gemini25} as sparse mixture-of-experts (MoE) transformers that decouple total stored capacity from per-token active compute, while leaving both total and active parameter counts undisclosed. Architectures and parameter counts for GPT-4o and GPT-4o-mini are also undisclosed. Rather than treating these eleven systems as a uniform dense scale ladder, we separate open-weight dense models, documented sparse MoE models, and undisclosed API models across our tables and analysis. Because architecture, parameter count, training data, and post-training vary together across this panel, cross-model differences remain descriptive. Sparse MoE routing is therefore an explicit architectural factor rather than a measured causal explanation of differences between Gemini-2.0-Flash and Gemini-2.5-Flash.

\subsection{Datasets, Conditions, and Generation Setup}\label{sec:datasets}

\begin{table}[!htbp]
\centering
\footnotesize
\caption[Evaluation datasets across the study's two diagnostic axes]{Evaluation datasets across the two diagnostic axes. The upper block lists the three Python code-generation benchmarks. The lower block lists the CoDeC corpora designated as \emph{Unseen} or \emph{Seen} following Zawalski et~al.~\cite{zawalski2025detecting}.}\label{tab:datasets}
\setlength{\tabcolsep}{6pt}
\renewcommand{\arraystretch}{1.15}
\begin{tabular}{@{}lll@{}}
\toprule
Dataset & Domain / Role & Released \\
\midrule
\multicolumn{3}{@{}l}{\textit{I/O isomorphism and input-side perturbations}} \\
MBPP~\cite{austin2021program}            & Mostly-basic Python          & Aug 2021 \\
EffiBench~\cite{huang2024effibench}      & Efficiency                   & Nov 2024 \\
BigOBench~\cite{chambon2025bigo}         & Algorithmic complexity       & Mar 2025 \\
\midrule
\multicolumn{3}{@{}l}{\textit{Generation-side likelihood probe (CoDeC)}} \\
\texttt{gpqa\_diamond}~\cite{rein2024gpqa}              & Graduate-level Q\&A (\emph{Unseen})      & Nov 2023 \\
\texttt{livecodebench\_v5}~\cite{jain2024livecodebench} & Competitive programming (\emph{Unseen})  & Jan 2025 \\
\texttt{wikipedia} (Pile)~\cite{gao2020pile}            & Encyclopedic text (\emph{Seen})          & Dec 2020 \\
\texttt{hackernews} (Pile)~\cite{gao2020pile}           & Web forum text (\emph{Seen})             & Dec 2020 \\
\texttt{cc\_2024\_high}~\cite{zawalski2025detecting}    & Nemotron-CC web text (\emph{Seen}$^{\dagger}$) & 2024 \\
\botrule
\end{tabular}

\vspace{2pt}
{\scriptsize $^{\dagger}$ Substituted for \texttt{hackernews} when probing Nemotron-4-340B-Instruct, following the corpus-overlap designation of Zawalski et al.~\cite{zawalski2025detecting}.}
\end{table}

\noindent\textbf{Datasets.} We evaluate on three Python benchmarks spanning different task difficulties and release dates (Table~\ref{tab:datasets}). MBPP sits at the easy end of the spectrum and is widely used in code LLM evaluation~\cite{jain2024livecodebench, djire2025memorization, riddell2024quantifying}, with every model in our study released after its publication. EffiBench and BigOBench were released in 2024 and 2025, though release dates alone cannot confirm whether individual tasks appeared in pretraining corpora. All three benchmarks use Python exclusively, removing cross-language variation. Because our I/O transforms require exact recovery by inversion across each benchmark's I/O types as well as supported test extraction, we exclude 16 of 257 MBPP records, 16 of 338 EffiBench records, and 19 of 640 BigOBench records that do not pass this check. The main evaluation therefore uses 241 MBPP, 322 EffiBench, and 621 BigOBench records (302 distinct BigOBench problem IDs), applying the same task mask across all paired conditions.

\noindent\textbf{Evaluation conditions.}
We evaluate six primary conditions across the generation benchmarks. These are the unmodified \textsc{Original} baseline, the full I/O isomorphism contract (\textsc{Iso}), input-only decoding (\textsc{In-only}, $f \circ E_X^{-1}$), output-only encoding (\textsc{Out-only}, $E_Y \circ f$), and two input-side lexical baselines (\textsc{Syn-20\%} and \textsc{Syn-40\%}).

\noindent\textbf{Synonym fuzzing protocol.} Following the perturbation-sensitivity approach of Djir{\'e} et~al.~\cite{euraste2026learned}, we build an input-side lexical probe (\textsc{Syn-20\%} and \textsc{Syn-40\%}) by replacing each non-connector, non-code word in the natural-language prompt with a WordNet synonym at the target probability. WordNet substitution is a lightweight, deterministic, and narrower intervention than neural paraphrasing or structural rewrites. An eligible synonym may not exist for every word, part-of-speech matching can still drift in context, and the 20\% and 40\% labels are per-word replacement probabilities rather than exact shares of altered tokens. Changing surface wording can disrupt recall of a memorized solution, yet a small drop remains consistent with either recall or generalization, just as a large drop can reflect wording fragility on unmemorized tasks.

\noindent\textbf{Generation setup.} For each (task, condition) pair, we generate $n=5$ completions at temperature $T=0.0$. Setting $T=0.0$ removes deliberate sampling randomness across conditions, yet LLM inference can still vary across repeated calls (for example, from hosted-endpoint or accelerator nondeterminism), so the same prompt can produce different passing programs. Repeating each call $n=5$ times is a practical, budget-constrained choice rather than the result of a formal power analysis. It captures run-to-run variation when it occurs and gives a fuller picture of runtime opcode distributions across passing solutions, while deterministic endpoints return identical repeats. Across retained \textsc{Original} and full \textsc{Iso} groups with five nonempty completions, Gemini-2.0-Flash produces more than one distinct code string in 1,264 of 2,360 task--condition groups, compared with 98 of 2,368 for Codestral-22B. The decoding setup stays fixed across all conditions.

\noindent\textbf{Pass@1 and uncertainty.}
For record $i$, let $c_i$ of $n_i$ completions pass all tests. We average $c_i/n_i$ over records and multiply by 100. To measure uncertainty in condition-minus-\textsc{Original} pass@1 differences, we resample matched records 10,000 times with replacement and take the 2.5th and 97.5th percentiles, clustering by shared problem identifier on BigOBench (302 problem IDs on the validated cohort and 281 on the alternative-family cohort). Tables~\ref{tab:passk_bigo}--\ref{tab:passk_mbpp} report \textsc{Original} pass@1 scores alongside paired condition-minus-\textsc{Original} differences and 10,000-replicate 95\% bootstrap intervals for all eleven models across every condition on BigOBench, EffiBench, and MBPP. The Supplementary Material mirrors these intervals and provides the BigOBench shared-suite and contract-type sensitivity checks. Comparisons across conditions are descriptive and reported in absolute percentage-point differences alongside relative changes where noted. Reported confidence intervals compare each perturbed condition against \textsc{Original}, so comparisons between \textsc{Out-only} and \textsc{In-only} are descriptive rather than direct paired significance tests.

\subsection{Generation-Side Likelihood Protocol (CoDeC)}\label{sec:decoder_protocol}

We adopt CoDeC~\cite{zawalski2025detecting} as our direct state-of-the-art generation-side baseline because its in-context comparison can be computed via teacher-forced log-likelihood scoring without requiring reference models or corpus access. Each dataset receives a contamination score $S_{\mathrm{CoDeC}}(D) = (1/N)\sum_i \mathbf{1}[\Delta(x_i) < 0]$, where $\Delta(x_i)$ is the change in mean token log-likelihood of target $x_i$ when adding in-context samples from the same dataset. In-context examples typically boost confidence for unseen data but may \emph{reduce} it when the dataset was memorized during training by disrupting learned retrieval patterns. The dataset-level AUC quantifies separation between seen and unseen datasets. Formally, with seen-score set $S^{+}$ and unseen-score set $S^{-}$,
\[
\mathrm{AUC} = \frac{1}{|S^{+}|\,|S^{-}|} \sum_{s^{+}\in S^{+}}\sum_{s^{-}\in S^{-}} \left[\mathbf{1}(s^{+}>s^{-}) + 0.5\,\mathbf{1}(s^{+}=s^{-})\right].
\]

To keep large-model scoring feasible, we run an exploratory four-dataset evaluation using two designated seen and two designated unseen datasets per model. We designate \texttt{gpqa\_diamond}~\cite{rein2024gpqa} and \texttt{livecodebench\_v5}~\cite{jain2024livecodebench} as unseen following the baseline setup, noting that release dates provide temporal evidence rather than proof of item-level absence from training. For the seen datasets, we follow Zawalski et al.~\cite{zawalski2025detecting} and use \texttt{hackernews} and \texttt{wikipedia} from the Pile~\cite{gao2020pile}. For Nemotron-4-340B-Instruct, we replace \texttt{hackernews} with \texttt{cc\_2024\_high}, the 2024 high-quality CommonCrawl subset of Nemotron-CC designated in Zawalski et al.~\cite{zawalski2025detecting}. Three limits constrain any conclusion from these scores. First, Pile membership is documented for Pythia but remains probable rather than verified for the other model families, confounding label certainty with model family and size. Second, keeping the web-text seen corpora preserves continuity with Zawalski et al.~\cite{zawalski2025detecting} but creates a domain mismatch against the code and graduate-Q\&A unseen corpora. Third, with only two datasets per class, AUC averages just four cross-class pairs and can take only the values 0, 25, 50, 75, and 100\% without ties. We therefore treat this axis as an exploratory transferability check rather than a full scale evaluation.

\subsection{I/O Isomorphism Protocol (Metamorphic Testing for Code LLMs)}\label{sec:iso_protocol}

A coding-benchmark instance defines a mapping $f:\mathcal{X}\to\mathcal{Y}$ over supported serialized input and output values. We define a family of invertible value transforms parameterized by $\theta$:
\[
  T_\theta:\mathbb Z\to\mathcal I_\theta:=T_\theta(\mathbb Z),\qquad T_\theta^{-1}:\mathcal I_\theta\to\mathbb Z,\quad T_\theta^{-1}(T_\theta(t))=t.
\]
For the main experiments, we use affine integer isomorphisms:
\[
  T_\theta(t) = at + b,\quad a\in\mathbb Z\setminus\{0\},\ b\in\mathbb Z, \qquad T_\theta^{-1}(t') = \frac{t'-b}{a}.
\]
For affine transforms, the image is $a\mathbb{Z}+b$, on which $T_\theta^{-1}$ is defined. The released generator samples $a$ uniformly from $\{2,3,5,7,11\}$ and $b$ uniformly from $\{-100,\ldots,100\}$ once per dataset transformation, and seed 42 yields $(a,b)=(2,-94)$ in our runs. A controlled study of how drop size varies with constant size and numeric scale at matched model scale is left to future work. Original tests $(x,y)$ become $(x',y')$ with $x'=E_X(x)$ and $y'=E_Y(y)$ under the serialized-value extensions below. The prompt is augmented with a \emph{contract} specifying $a$ and $b$, along with instructions to decode inputs, solve, and return encoded outputs. We additionally ablate with two alternative bijection families, base conversion and cubic polynomials, to test whether the observed brittleness generalizes beyond affine transforms (described in Section~\ref{sec:ablation_iso}).

\noindent\textbf{Structured I/O and supported domains.}
Our dataset adapters operate on serialized input and output values. The extensions $E_X$ and $E_Y$ apply the scalar transform to every matched signed integer token while leaving surrounding text, container delimiters, Boolean literals (\texttt{True}/\texttt{False}), and nonnumeric strings untouched. Numeric spans inside strings, lists, tuples, and records follow the same token rule, so the affine map sends $[2,\mathrm{True},\texttt{``A2''}]$ to $[-90,\mathrm{True},\texttt{``A-90''}]$, whereas ordinary decimal fractions fall outside it. Because the archived prompt instructs the model to transform integers without explicitly stating that Boolean literals stay unchanged or that numeric spans inside strings are transformed, these edge cases introduce contract ambiguity that we track in our failure audit and validity analysis. Literal Boolean expected outputs (\texttt{True}/\texttt{False} or \texttt{true}/\texttt{false}, including inside containers) appear in 40 of 241 retained MBPP records, 22 of 322 EffiBench records, and none of the shared public/private output suites across the 621 BigOBench records. Quoted strings containing a transformed integer span appear in 12 of 241 MBPP records, whereas EffiBench and BigOBench use untyped serialized text that cannot give an exhaustive count of semantically numeric strings. These figures reflect benchmark prevalence rather than failed-task counts. To test whether Full-\textsc{Iso} losses depend on these flagged record types, we run a post-hoc sensitivity check on saved outcomes for Codestral-22B, Gemini-2.0-Flash, and Gemini-2.5-Flash using the same pre-identified type mask on both \textsc{Original} and Full~\textsc{Iso} (excluding the 49 union Boolean/numeric-string records on MBPP to leave 192, and 22 Boolean records on EffiBench to leave 300, with 10,000-replicate paired 95\% bootstrap intervals in Supplementary Material, Table~S3). We restrict the supported domain to serialized values recovered exactly by the inverse, $E^{-1}(E(v))=v$. On this domain, $E_X:\mathcal X\to E_X(\mathcal X)$ and $E_Y:\mathcal Y\to E_Y(\mathcal Y)$ are bijections onto their images, and inversion is required only on those images.

\noindent\textbf{Correctness equivalence (the metamorphic relation).} With these bijections onto $\mathcal X'$ and $\mathcal Y'$,
\[
  f(x)=y \;\;\Longleftrightarrow\;\; E_Y\!\bigl(f\bigl(E_X^{-1}(x')\bigr)\bigr) = y'.
\]
This equivalence holds on the stated images whenever the prompt and test oracle implement the same mapping, while the composed task adds the arithmetic and serialization work of the wrapper.

\noindent\textbf{I/O validation and evaluation.}
As noted in Section~\ref{sec:datasets}, we omit rather than repair any record whose tests fail exact metamorphic round-trip verification or test extraction. In retained records, MBPP transforms function arguments and expected integer values inside equality assertions (leaving Boolean expectations unchanged), while EffiBench and BigOBench transform their serialized input and output fields. The evaluation runner checks candidate outputs against these transformed oracles. This screen verifies test extraction and exact round-trip serialization on the retained domain rather than proving every benchmark task's semantic oracle independently.

\noindent\textbf{One-sided partial contracts.}
To separate input decoding from output encoding under the same affine transform ($a=2, b=-94$), we evaluate two one-sided partial contracts alongside full \textsc{Iso}. \textsc{In-only} transforms test inputs and expects unencoded outputs ($f \circ E_X^{-1}$, corresponding to the input-transformation partial condition), whereas \textsc{Out-only} leaves test inputs unchanged and requires affine-encoded integer outputs ($E_Y \circ f$, corresponding to the output-transformation partial condition). Because decoding transformed inputs via $(x'-b)/a$ and generating affine-encoded outputs via $ay+b$ impose unequal arithmetic and generation-side compliance demands, any pass@1 gap between \textsc{In-only} and \textsc{Out-only} is read as asymmetric contract and output-compliance difficulty rather than evidence of a separate neural encoder component.

\subsection{Dynamic Opcode Tracing and Distributional Divergence}\label{sec:opcode_protocol}

Pass@$k$ measures whether a model produces \emph{any} correct solution, but it says nothing about \emph{what kind} of computation runs. Static bytecode histograms also count unused helper functions and weight hot loops equally with one-time setup lines. To observe runtime execution directly, we replay each generated Python completion under its test suite (Python 3.14.10) and count executed Python bytecode instructions emitted by candidate code only, excluding test-runner harness code and native C-library internals. We report this tracing pipeline for Codestral-22B, Gemini-2.0-Flash, and Gemini-2.5-Flash on the validated benchmarks (Figures~\ref{fig:entropy}--\ref{fig:jsd} and Table~\ref{tab:jsd_summary}). Identical source--oracle pairs are executed once while preserving per-completion counts, uncensored replays match stored pass/fail outcomes with zero disagreements, and traces that hit time or memory limits are excluded.

\noindent\textbf{Shared test alignment.}
On MBPP, tracing counts candidate instructions during each assertion while excluding module initialization. On EffiBench and BigOBench, tracing counts candidate-region instructions inside each fresh test process. Because BigOBench \textsc{Original} and synonym suites include additional generated tests whereas \textsc{Iso} uses only public and private tests, all BigOBench dynamic entropy and JSD comparisons restrict tracing to the shared public and private tests verified against the affine mapping. This gives \textsc{Iso} and synonym contrasts the exact same test workload while preserving full-suite passing eligibility.

\noindent\textbf{Entropy, JSD, and executed instruction counts.}
For each executed trace with normalized opcode-frequency distribution $\pi(o)$, we compute its Shannon entropy
\[
  H(\pi) = -\sum_{o\in\mathcal{O}} \pi(o)\,\log_2\pi(o).
\]
Figure~\ref{fig:entropy} reports one mean shared-test entropy per saved completion, split into passing replays (\textit{Working}) and all nonempty uncensored traces (\textit{Combined}, where failed suites stop at their first failure). For paired divergence (Figure~\ref{fig:jsd} and Table~\ref{tab:jsd_summary}), we require at least one complete passing replay in both \textsc{Original} and the perturbed condition so both profiles execute the same matched test workload. At each matched test, we average normalized opcode vectors across complete passing replays, compute the symmetric base-2 Jensen-Shannon divergence (JSD $\in [0,1]$) against \textsc{Original}, and average JSD across matched tests. We report $\mathrm{JSD}\leq 0.01$ as a descriptive near-zero convention and examine absolute executed instruction counts alongside JSD, since normalized distributions divide out total loop iterations.

\subsection{Source-Level Failure Audit}\label{sec:source_audit}

To measure how often failing perturbed programs preserve their task computation, we conducted a source-level failure audit of Gemini-2.0-Flash completions on the 241 MBPP tasks. A task is eligible when at least one of five saved \textsc{Original} completions passes and at least one perturbed completion fails. With seed 20261126, we uniformly select one passing \textsc{Original} and one failing perturbed completion per eligible task, sampling 20 of 66 eligible \textsc{Iso} tasks (independent of opcode divergence) and covering all 12 \textsc{Syn-20\%} and 17 \textsc{Syn-40\%} eligible tasks (tasks can recur across conditions). After reproducing each selected pass and failure, targeted diagnostic repairs are tested against all saved tests and assigned mutually exclusive categories, archiving all case records and diffs. All 49 audited cases, including the code pairs, diagnostic repair diffs, and category labels, were human reviewed. Boundary-repair categories are restricted to I/O-interface edits that preserve the perturbed program's existing computation, while separate mutually exclusive categories record core computation or task-logic errors, ambiguous numeric-text contract cases, preexisting output-precision requirements, and changed-literal mismatches. Raw outputs and official scores remain unchanged. Counts describe selected failures for one model rather than shares of net pass@1 loss.

\section{Results}\label{sec:results}

Tables~\ref{tab:passk_bigo}--\ref{tab:passk_mbpp} summarize pass@1 and 95\% bootstrap confidence intervals across the eleven code-generation models on BigOBench, EffiBench, and MBPP. Across these benchmarks, synonym sensitivity varies widely by model and architecture, while the Full~\textsc{Iso} contract lowers pass@1 across every model, often steeply. Yet on compute-heavy tasks, passing runtime opcode profiles stay close to \textsc{Original} even when pass@1 falls sharply, while failing traces expose altered runtime profiles hidden by pass@1 alone. Because the generation-side CoDeC evaluation uses a separate model and dataset panel, we interpret each diagnostic axis on its own panel.

\begin{table}[!htbp]
\centering
\caption[BigOBench pass@1 and 95\% bootstrap CIs across all eleven models]{BigOBench pass@1 (\%) and 10,000-replicate 95\% percentile bootstrap CIs across all eleven models and six primary conditions (621 records clustered across 302 problem IDs), grouped by architecture (MoE = documented sparse MoE, Und.\ = undisclosed API, Dense = open-weight dense, exact checkpoints in Table~\ref{tab:models}). \textsc{Orig} gives per-score pass@1 (\%) with per-score CIs, and $\Delta$ columns give paired condition-minus-\textsc{Original} differences (pp) with paired CIs, displayed to one decimal place. \textsc{In-only} transforms inputs only ($f \circ E_X^{-1}$), and \textsc{Out-only} transforms outputs only ($E_Y \circ f$).}\label{tab:passk_bigo}
\fontsize{6.5pt}{7.5pt}\selectfont
\renewcommand{\ci}[2]{\begin{tabular}[c]{@{}r@{}}#1\\[-1.0pt]{\fontsize{5.2pt}{5.8pt}\selectfont\color{black!75}#2}\end{tabular}}
\setlength{\tabcolsep}{1.5pt}
\renewcommand{\arraystretch}{1.22}
\begin{tabular}{@{}ll r rrrrr@{}}
\toprule
 & & \multicolumn{1}{c}{\textbf{Score}} & \multicolumn{5}{c}{\textbf{Paired Diff.\ vs.~Orig ($\Delta$ pp, [95\% CI])}} \\
\cmidrule(lr){3-3}\cmidrule(lr){4-8}
Model & Arch. & Orig & $\Delta$\,Iso & $\Delta$\,In & $\Delta$\,Out & $\Delta$\,S20 & $\Delta$\,S40 \\
\midrule
Gemini-2.5-Flash     & MoE   & \ci{43.6}{[38.3,48.9]} & \ci{$-$17.5}{[$-$22.0,$-$12.9]} & \ci{$-$6.5}{[$-$10.5,$-$2.6]} & \ci{$-$11.8}{[$-$16.1,$-$7.6]} & \ci{$+$1.4}{[$-$2.0,$+$5.0]} & \ci{$+$2.8}{[$-$0.9,$+$6.5]} \\
Gemini-2.0-Flash     & MoE   & \ci{66.6}{[61.5,71.5]} & \ci{$-$14.7}{[$-$20.0,$-$9.5]} & \ci{$-$10.1}{[$-$14.6,$-$5.7]} & \ci{$-$2.7}{[$-$5.8,$+$0.4]} & \ci{$-$3.5}{[$-$6.8,$-$0.2]} & \ci{$-$5.4}{[$-$8.8,$-$1.9]} \\
\addlinespace[2pt]
GPT-4o               & Und.  & \ci{50.2}{[44.9,55.4]} & \ci{$-$12.2}{[$-$16.1,$-$8.3]} & \ci{$-$3.0}{[$-$5.4,$-$0.8]} & \ci{$-$8.8}{[$-$12.0,$-$5.4]} & \ci{$-$1.1}{[$-$3.2,$+$1.1]} & \ci{$-$1.4}{[$-$3.5,$+$0.6]} \\
GPT-4o-mini          & Und.  & \ci{41.3}{[36.1,46.6]} & \ci{$-$15.9}{[$-$20.0,$-$12.0]} & \ci{$-$8.4}{[$-$12.3,$-$4.6]} & \ci{$-$13.3}{[$-$17.5,$-$9.2]} & \ci{$-$4.5}{[$-$7.6,$-$1.5]} & \ci{$-$7.8}{[$-$10.9,$-$4.9]} \\
\addlinespace[2pt]
Llama-3.1-70B        & Dense & \ci{41.9}{[36.7,47.2]} & \ci{$-$20.8}{[$-$25.5,$-$16.2]} & \ci{$-$8.8}{[$-$12.5,$-$5.2]} & \ci{$-$13.8}{[$-$18.1,$-$9.5]} & \ci{$-$3.7}{[$-$6.1,$-$1.5]} & \ci{$-$10.6}{[$-$14.3,$-$7.1]} \\
Qwen2.5-Coder-32B    & Dense & \ci{30.4}{[25.6,35.3]} & \ci{$-$11.1}{[$-$15.3,$-$7.1]} & \ci{$-$4.6}{[$-$7.4,$-$1.9]} & \ci{$-$7.8}{[$-$11.0,$-$4.7]} & \ci{$-$2.5}{[$-$5.6,$+$0.6]} & \ci{$-$3.9}{[$-$6.8,$-$1.1]} \\
Codestral-22B        & Dense & \ci{22.4}{[17.6,27.2]} & \ci{$-$9.4}{[$-$14.2,$-$4.7]} & \ci{$-$4.1}{[$-$7.6,$-$0.7]} & \ci{$-$8.2}{[$-$12.7,$-$3.9]} & \ci{$-$5.1}{[$-$8.7,$-$1.5]} & \ci{$-$6.2}{[$-$10.2,$-$2.5]} \\
StarCoder2-15B       & Dense & \ci{0.6}{[0.0,1.6]} & \ci{$-$0.6}{[$-$1.6,0.0]} & \ci{$-$0.2}{[$-$0.4,0.0]} & \ci{$-$0.6}{[$-$1.6,0.0]} & \ci{$-$0.4}{[$-$1.5,$+$0.4]} & \ci{$-$0.6}{[$-$1.6,0.0]} \\
CodeLlama-13B        & Dense & \ci{2.2}{[0.6,3.9]} & \ci{$-$0.4}{[$-$2.4,$+$1.6]} & \ci{$-$0.2}{[$-$1.8,$+$1.2]} & \ci{$-$1.0}{[$-$2.5,$+$0.3]} & \ci{$-$1.1}{[$-$2.5,$+$0.1]} & \ci{$-$1.4}{[$-$2.8,0.0]} \\
Llama-3.1-8B         & Dense & \ci{11.4}{[8.2,14.9]} & \ci{$-$7.3}{[$-$11.0,$-$3.8]} & \ci{$-$3.9}{[$-$7.1,$-$0.9]} & \ci{$-$6.5}{[$-$10.1,$-$3.1]} & \ci{$-$2.9}{[$-$6.1,$+$0.1]} & \ci{$-$8.9}{[$-$12.4,$-$5.6]} \\
DeepSeek-Coder-6.7B  & Dense & \ci{14.1}{[10.4,18.0]} & \ci{$-$9.2}{[$-$12.7,$-$5.9]} & \ci{$-$4.5}{[$-$7.7,$-$1.4]} & \ci{$-$7.4}{[$-$11.2,$-$3.8]} & \ci{$-$6.0}{[$-$9.9,$-$2.2]} & \ci{$-$9.2}{[$-$13.5,$-$5.2]} \\
\botrule
\end{tabular}
\end{table}

\begin{table}[!htbp]
\centering
\caption[EffiBench pass@1 and 95\% bootstrap CIs across all eleven models]{EffiBench pass@1 (\%) and 10,000-replicate 95\% percentile bootstrap CIs across all eleven models and six primary conditions (322 records), formatted as in Table~\ref{tab:passk_bigo}.}\label{tab:passk_effi}
\fontsize{6.5pt}{7.5pt}\selectfont
\renewcommand{\ci}[2]{\begin{tabular}[c]{@{}r@{}}#1\\[-1.0pt]{\fontsize{5.2pt}{5.8pt}\selectfont\color{black!75}#2}\end{tabular}}
\setlength{\tabcolsep}{1.5pt}
\renewcommand{\arraystretch}{1.22}
\begin{tabular}{@{}ll r rrrrr@{}}
\toprule
 & & \multicolumn{1}{c}{\textbf{Score}} & \multicolumn{5}{c}{\textbf{Paired Diff.\ vs.~Orig ($\Delta$ pp, [95\% CI])}} \\
\cmidrule(lr){3-3}\cmidrule(lr){4-8}
Model & Arch. & Orig & $\Delta$\,Iso & $\Delta$\,In & $\Delta$\,Out & $\Delta$\,S20 & $\Delta$\,S40 \\
\midrule
Gemini-2.5-Flash     & MoE   & \ci{26.0}{[21.6,30.7]} & \ci{$-$13.7}{[$-$17.3,$-$9.9]} & \ci{$-$3.9}{[$-$6.7,$-$1.1]} & \ci{$-$10.1}{[$-$13.5,$-$6.7]} & \ci{$+$0.5}{[$-$2.0,$+$3.0]} & \ci{$+$1.8}{[$-$0.6,$+$4.3]} \\
Gemini-2.0-Flash     & MoE   & \ci{54.0}{[48.6,59.2]} & \ci{$-$23.2}{[$-$28.5,$-$18.1]} & \ci{$-$7.0}{[$-$11.1,$-$2.9]} & \ci{$-$17.4}{[$-$22.3,$-$12.6]} & \ci{$-$1.1}{[$-$4.5,$+$2.4]} & \ci{$-$2.4}{[$-$6.1,$+$1.2]} \\
\addlinespace[2pt]
GPT-4o               & Und.  & \ci{62.1}{[56.9,67.4]} & \ci{$-$27.7}{[$-$33.0,$-$22.7]} & \ci{$-$9.3}{[$-$13.4,$-$5.3]} & \ci{$-$21.3}{[$-$26.7,$-$16.0]} & \ci{$-$0.2}{[$-$2.1,$+$1.7]} & \ci{$-$1.7}{[$-$4.7,$+$1.2]} \\
GPT-4o-mini          & Und.  & \ci{47.7}{[42.2,53.2]} & \ci{$-$25.6}{[$-$30.9,$-$20.4]} & \ci{$-$10.1}{[$-$14.3,$-$6.0]} & \ci{$-$19.9}{[$-$24.7,$-$15.2]} & \ci{$-$3.6}{[$-$6.8,$-$0.5]} & \ci{$-$7.5}{[$-$11.1,$-$4.1]} \\
\addlinespace[2pt]
Llama-3.1-70B        & Dense & \ci{36.1}{[31.0,41.3]} & \ci{$-$22.6}{[$-$28.3,$-$17.0]} & \ci{$-$13.0}{[$-$17.8,$-$8.1]} & \ci{$-$19.1}{[$-$23.7,$-$14.6]} & \ci{$-$3.4}{[$-$7.3,$+$0.6]} & \ci{$-$12.2}{[$-$16.5,$-$7.8]} \\
Qwen2.5-Coder-32B    & Dense & \ci{40.0}{[34.8,45.3]} & \ci{$-$19.8}{[$-$24.7,$-$15.2]} & \ci{$-$8.9}{[$-$12.9,$-$4.9]} & \ci{$-$12.2}{[$-$16.6,$-$8.0]} & \ci{$-$4.6}{[$-$8.9,$-$0.2]} & \ci{$-$10.0}{[$-$14.6,$-$5.3]} \\
Codestral-22B        & Dense & \ci{20.5}{[16.1,25.2]} & \ci{$-$9.3}{[$-$13.7,$-$5.0]} & \ci{$-$3.1}{[$-$6.6,$+$0.3]} & \ci{$-$7.7}{[$-$11.9,$-$3.6]} & \ci{$-$2.6}{[$-$6.0,$+$0.7]} & \ci{$-$14.1}{[$-$18.6,$-$9.8]} \\
StarCoder2-15B       & Dense & \ci{3.5}{[1.6,5.7]} & \ci{$-$3.5}{[$-$5.7,$-$1.6]} & \ci{$-$1.4}{[$-$3.6,$+$0.7]} & \ci{$-$2.3}{[$-$4.5,$-$0.2]} & \ci{$-$3.2}{[$-$5.3,$-$1.2]} & \ci{$-$2.9}{[$-$5.0,$-$1.0]} \\
CodeLlama-13B        & Dense & \ci{0.4}{[0.0,1.1]} & \ci{$-$0.4}{[$-$1.1,0.0]} & \ci{$-$0.2}{[$-$0.9,$+$0.4]} & \ci{$-$0.4}{[$-$1.1,0.0]} & \ci{$+$5.8}{[$+$3.6,$+$8.3]} & \ci{$+$4.8}{[$+$2.8,$+$7.1]} \\
Llama-3.1-8B         & Dense & \ci{14.3}{[10.6,18.1]} & \ci{$-$10.8}{[$-$14.8,$-$6.9]} & \ci{$-$5.8}{[$-$9.3,$-$2.2]} & \ci{$-$9.3}{[$-$13.2,$-$5.5]} & \ci{$-$3.1}{[$-$6.3,$+$0.1]} & \ci{$-$4.4}{[$-$8.4,$-$0.5]} \\
DeepSeek-Coder-6.7B  & Dense & \ci{9.2}{[6.2,12.5]} & \ci{$-$6.1}{[$-$9.7,$-$2.6]} & \ci{$-$3.2}{[$-$6.8,$+$0.2]} & \ci{$-$5.4}{[$-$8.4,$-$2.5]} & \ci{$-$1.1}{[$-$4.5,$+$2.1]} & \ci{$-$3.2}{[$-$6.5,$-$0.1]} \\
\botrule
\end{tabular}
\end{table}

\begin{table}[!htbp]
\centering
\caption[MBPP pass@1 and 95\% bootstrap CIs across all eleven models]{MBPP pass@1 (\%) and 10,000-replicate 95\% percentile bootstrap CIs across all eleven models and six primary conditions (241 records), formatted as in Table~\ref{tab:passk_bigo}.}\label{tab:passk_mbpp}
\fontsize{6.5pt}{7.5pt}\selectfont
\renewcommand{\ci}[2]{\begin{tabular}[c]{@{}r@{}}#1\\[-1.0pt]{\fontsize{5.2pt}{5.8pt}\selectfont\color{black!75}#2}\end{tabular}}
\setlength{\tabcolsep}{1.5pt}
\renewcommand{\arraystretch}{1.22}
\begin{tabular}{@{}ll r rrrrr@{}}
\toprule
 & & \multicolumn{1}{c}{\textbf{Score}} & \multicolumn{5}{c}{\textbf{Paired Diff.\ vs.~Orig ($\Delta$ pp, [95\% CI])}} \\
\cmidrule(lr){3-3}\cmidrule(lr){4-8}
Model & Arch. & Orig & $\Delta$\,Iso & $\Delta$\,In & $\Delta$\,Out & $\Delta$\,S20 & $\Delta$\,S40 \\
\midrule
Gemini-2.5-Flash     & MoE   & \ci{81.5}{[76.8,86.1]} & \ci{$-$31.5}{[$-$36.9,$-$26.3]} & \ci{$-$12.5}{[$-$16.9,$-$8.2]} & \ci{$-$25.4}{[$-$30.5,$-$20.4]} & \ci{$-$2.1}{[$-$5.5,$+$1.3]} & \ci{$-$1.5}{[$-$4.6,$+$1.4]} \\
Gemini-2.0-Flash     & MoE   & \ci{84.5}{[79.8,88.9]} & \ci{$-$22.6}{[$-$28.1,$-$17.3]} & \ci{$-$11.8}{[$-$16.3,$-$7.4]} & \ci{$-$21.9}{[$-$27.3,$-$16.7]} & \ci{$-$1.7}{[$-$4.5,$+$1.1]} & \ci{$-$4.1}{[$-$7.6,$-$0.8]} \\
\addlinespace[2pt]
GPT-4o               & Und.  & \ci{86.2}{[81.9,90.5]} & \ci{$-$26.8}{[$-$32.8,$-$20.7]} & \ci{$-$8.9}{[$-$12.9,$-$5.1]} & \ci{$-$22.0}{[$-$27.6,$-$16.4]} & \ci{$-$5.1}{[$-$8.9,$-$1.6]} & \ci{$-$8.1}{[$-$12.3,$-$4.1]} \\
GPT-4o-mini          & Und.  & \ci{74.8}{[69.4,80.1]} & \ci{$-$30.3}{[$-$36.3,$-$24.6]} & \ci{$-$14.0}{[$-$18.8,$-$9.5]} & \ci{$-$25.4}{[$-$31.1,$-$19.6]} & \ci{$-$5.4}{[$-$9.3,$-$1.7]} & \ci{$-$11.3}{[$-$17.4,$-$5.3]} \\
\addlinespace[2pt]
Llama-3.1-70B        & Dense & \ci{73.3}{[67.6,78.6]} & \ci{$-$32.4}{[$-$38.7,$-$26.3]} & \ci{$-$14.5}{[$-$19.5,$-$9.5]} & \ci{$-$24.6}{[$-$30.2,$-$19.2]} & \ci{$-$8.7}{[$-$13.9,$-$3.7]} & \ci{$-$24.1}{[$-$30.7,$-$17.8]} \\
Qwen2.5-Coder-32B    & Dense & \ci{84.6}{[79.9,88.9]} & \ci{$-$39.5}{[$-$46.3,$-$32.7]} & \ci{$-$17.2}{[$-$22.4,$-$12.0]} & \ci{$-$32.0}{[$-$38.0,$-$26.2]} & \ci{$-$6.7}{[$-$10.5,$-$3.2]} & \ci{$-$29.9}{[$-$36.3,$-$23.7]} \\
Codestral-22B        & Dense & \ci{75.5}{[70.1,80.9]} & \ci{$-$28.5}{[$-$34.9,$-$22.3]} & \ci{$-$15.3}{[$-$20.1,$-$10.7]} & \ci{$-$26.6}{[$-$32.8,$-$20.6]} & \ci{$-$8.2}{[$-$11.4,$-$5.3]} & \ci{$-$38.9}{[$-$45.1,$-$32.8]} \\
StarCoder2-15B       & Dense & \ci{25.5}{[20.2,31.1]} & \ci{$-$24.6}{[$-$30.5,$-$19.1]} & \ci{$-$11.4}{[$-$15.5,$-$7.6]} & \ci{$-$22.8}{[$-$28.3,$-$17.3]} & \ci{$-$18.5}{[$-$24.4,$-$12.8]} & \ci{$-$18.7}{[$-$24.8,$-$12.7]} \\
CodeLlama-13B        & Dense & \ci{13.3}{[9.5,17.3]} & \ci{$-$10.6}{[$-$14.8,$-$6.7]} & \ci{$-$5.2}{[$-$8.5,$-$2.2]} & \ci{$-$9.1}{[$-$13.3,$-$5.3]} & \ci{$+$4.9}{[$+$1.2,$+$8.7]} & \ci{$+$8.6}{[$+$3.9,$+$13.4]} \\
Llama-3.1-8B         & Dense & \ci{49.6}{[43.5,55.8]} & \ci{$-$34.5}{[$-$40.7,$-$28.5]} & \ci{$-$17.8}{[$-$23.9,$-$11.8]} & \ci{$-$28.9}{[$-$34.5,$-$23.2]} & \ci{$-$7.0}{[$-$10.7,$-$3.5]} & \ci{$-$27.2}{[$-$32.9,$-$21.7]} \\
DeepSeek-Coder-6.7B  & Dense & \ci{52.8}{[46.4,59.1]} & \ci{$-$35.6}{[$-$41.5,$-$29.8]} & \ci{$-$15.2}{[$-$20.3,$-$10.2]} & \ci{$-$30.0}{[$-$36.1,$-$24.1]} & \ci{$-$7.9}{[$-$12.6,$-$3.3]} & \ci{$-$21.6}{[$-$27.0,$-$16.4]} \\
\botrule
\end{tabular}
\end{table}

\subsection{Sensitivity to Input-Side Synonym Fuzzing Across Scale and Architectures}\label{sec:res_encoder}

Synonym sensitivity varies sharply across model scale, architecture, and benchmark rather than following a single parameter curve (Tables~\ref{tab:passk_bigo}--\ref{tab:passk_mbpp}).

\noindent\textbf{Documented sparse MoE and undisclosed API models show mostly small losses.}
Both sparse MoE Gemini models remain relatively insensitive to synonym fuzzing across all benchmarks, keeping absolute pass@1 losses below 6 percentage points (Tables~\ref{tab:passk_bigo}--\ref{tab:passk_mbpp}, with Gemini-2.5-Flash even showing small gains on BigOBench and EffiBench). Among undisclosed API models, GPT-4o likewise loses at most 8.1 points (on MBPP under \textsc{Syn-40}), whereas GPT-4o-mini loses slightly more on MBPP. Small losses remain consistent with either recall or generalization. Documented overlap between MBPP and public training corpora keeps contamination relevant~\cite{riddell2024quantifying}, yet per-task membership remains unknown for each evaluated model.

\noindent\textbf{Larger open-weight dense models (32B--70B) show steeper losses at the higher substitution rate.}
Llama-3.1-70B and Qwen2.5-Coder-32B absorb \textsc{Syn-20} with modest drops, then lose much more under \textsc{Syn-40} (Tables~\ref{tab:passk_bigo}--\ref{tab:passk_mbpp}). On MBPP (Table~\ref{tab:passk_mbpp}), for example, Llama-3.1-70B's loss widens from 8.7 to 24.1 percentage points and Qwen2.5-Coder-32B's from 6.7 to 29.9 points. Because we test only two replacement rates, these jumps show sharper lexical sensitivity rather than a general threshold.

\noindent\textbf{Smaller open-weight dense models (6.7B--22B) show substantial, heterogeneous losses.}
Most open-weight dense models at or below 22B parameters drop heavily on MBPP (Table~\ref{tab:passk_mbpp}). Under \textsc{Syn-40}, Codestral-22B loses 38.9 points on MBPP, and Llama-3.1-8B, DeepSeek-Coder-6.7B, and StarCoder2-15B show similarly steep drops. CodeLlama-13B is an outlier, scoring higher under synonym prompts on EffiBench and MBPP (Tables~\ref{tab:passk_effi} and~\ref{tab:passk_mbpp}). In saved completions, these gains coincide with far fewer invalid-Python syntax and \texttt{[PYTHON]} wrapper-formatting failures (for example, EffiBench syntax errors drop from 96.5\% in \textsc{Original} to 31.3\% under \textsc{Syn-20}, with a similar reduction on MBPP). This descriptive audit does not isolate causation or show that rescued programs share the same algorithm. Relative drops on EffiBench and BigOBench can look large whenever baseline accuracy is already low, and differences in task difficulty and unknown training membership prevent direct cross-benchmark contamination contrasts. Interpreting a synonym drop as memorization therefore requires model- and dataset-specific calibration. Auditing selected Gemini-2.0-Flash failures on MBPP (Section~\ref{sec:res_opcode_analysis}) confirms that synonym drops combine computation errors, output-contract slips, and lexical alterations to prompt meaning.

\noindent\textbf{Output-validity and block-extraction confounds in saved synonym runs.}
Inspecting saved Codestral-22B MBPP completions shows why a large synonym drop cannot be read directly as lost recall. Among MBPP tasks where all five \textsc{Original} completions pass, 81.2\% of \textsc{Syn-40} failures are rejected as syntactically invalid Python. Roughly one-fifth of failed raw responses (21.9\%) still contain a complete fenced Python block whose AST matches a passing \textsc{Original} solution, but the longest-block extractor selects a different fragment instead. Similar syntax and extraction failures appear under \textsc{Syn-20}, and Codestral even fails occasionally on prompts left unchanged by synonym sampling across differing batch sizes. Neither Gemini model exhibits unchanged-prompt failures or bypassed exact-AST blocks in its corresponding MBPP cohort, whereas StarCoder2-15B synonym failures hit output token limits (\texttt{MAX\_TOKENS}). Bare synonym pass@1 losses therefore mix lexical drift, output formatting, answer extraction, and token limits with task logic.

\begin{tcolorbox}[emserq]
\textbf{RQ1.}~\emph{How does sensitivity to input-side synonym substitutions vary across model scale and architectures (dense vs.~sparse MoE)?}\\[3pt]
\textbf{Sensitivity varies sharply across scale, model family, and dense versus sparse MoE architectures rather than following a single parameter ladder.} Sparse MoE Gemini-2.0-Flash loses at most 5.4 points and Gemini-2.5-Flash loses at most 2.1 points across synonym runs, and undisclosed API model GPT-4o loses at most 8.1 points. By contrast, open-weight dense Codestral-22B loses 38.9 points on MBPP under Syn-40, while dense Llama-3.1-70B and Qwen2.5-Coder-32B lose 24.1 and 29.9 points. Closer inspection of failed runs also shows that synonym drops stem from multiple failure sources, including computation errors, altered prompt meaning, output-contract slips, invalid Python syntax, block-extraction misses, and token-limit cutoffs.
\end{tcolorbox}

\subsection{Exploratory Generation-Side CoDeC Evaluation}\label{sec:res_decoder}

\begin{table}[!htbp]
\setlength{\tabcolsep}{4pt}
\renewcommand{\arraystretch}{1.10}
\caption[CoDeC contamination scores across the evaluated models]{CoDeC contamination scores across the seven evaluated models (two designated \emph{Seen} and two designated \emph{Unseen} datasets per run). \emph{Seen} and \emph{Unseen} report the mean fraction of targets whose log-likelihood decreases under in-context examples, and AUC averages four cross-class comparisons.}\label{tab:codec_large_models}
\centering
\footnotesize
\begin{tabular}{@{}l r c c c@{}}
\toprule
\textbf{Model} & \textbf{Params} & \textbf{Seen (\%)} & \textbf{Unseen (\%)} & \textbf{AUC (\%)} \\
\midrule
Pythia-410M     & 0.4B & 71.0 & 24.0 & 100.0 \\
Pythia-1.4B     & 1.4B & 73.5 & 21.5 & 100.0 \\
Pythia-12B      & 12B  & 75.0 & 17.0 & 100.0 \\
Llama-3.1-70B   & 70B  & 8.0  & 9.0  & 25.0 \\
davinci-002     & ---  & 43.5 & 31.0 & 75.0 \\
Nemotron-4-340B & 340B & 26.0 & 22.5 & 75.0 \\
Llama-3.1-405B  & 405B & 7.5  & 2.0  & 75.0 \\
\botrule
\end{tabular}
\end{table}

\begin{figure}[!htbp]
  \centering
  \subfloat[]{\includegraphics[width=0.7\columnwidth]{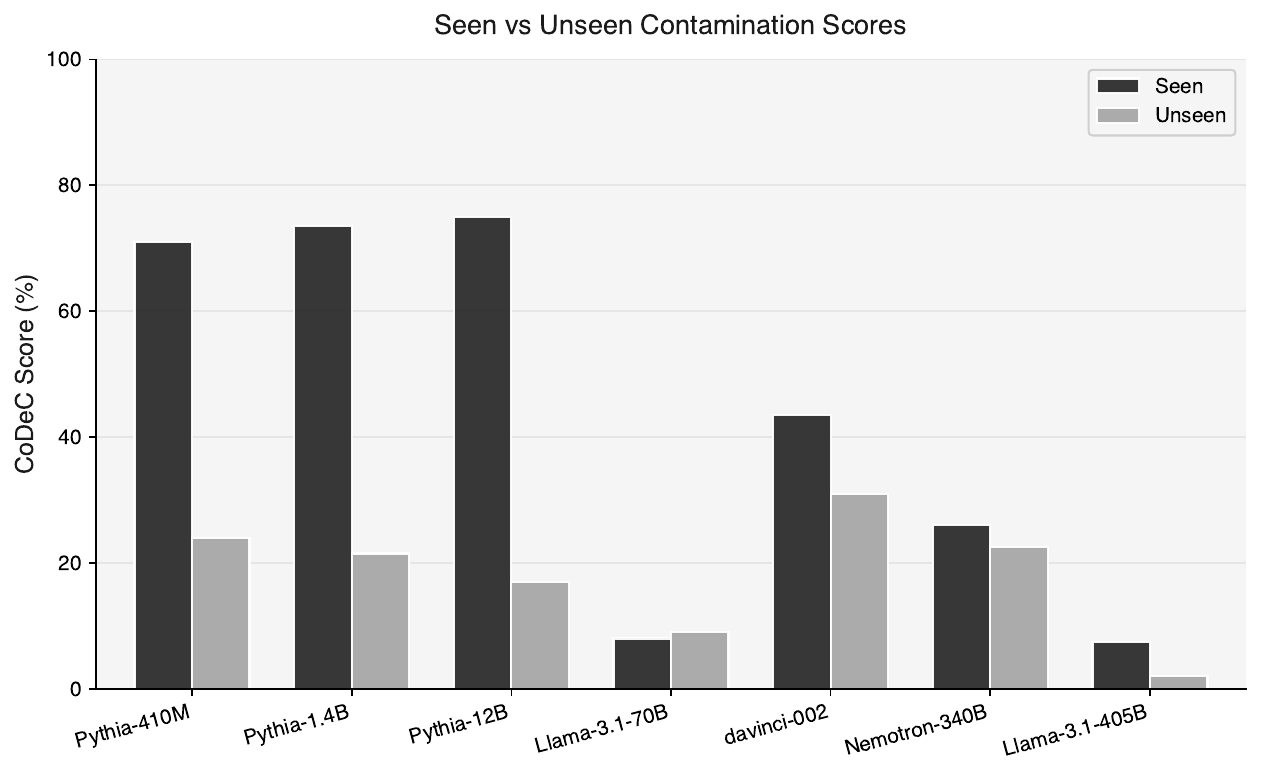}\label{fig:codec_scores}}
  \par\vspace{0.2em}
  \subfloat[]{\includegraphics[width=0.7\columnwidth]{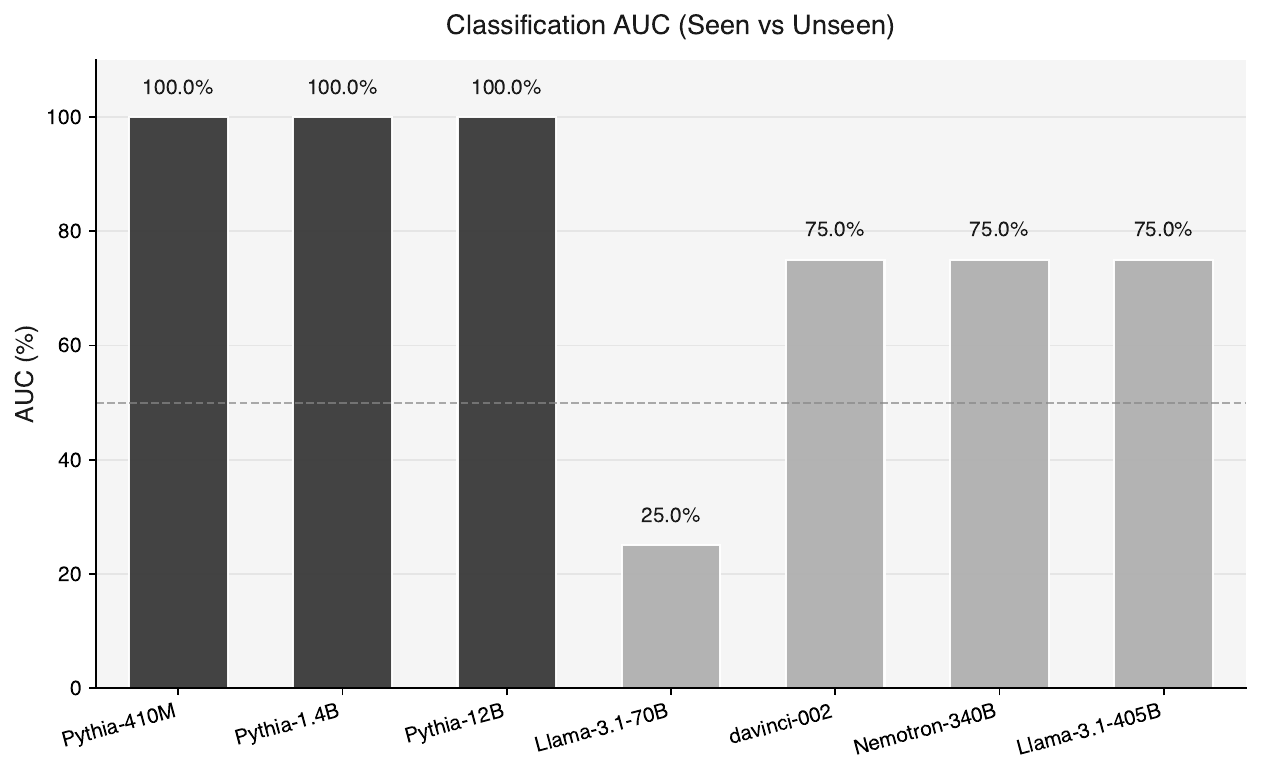}\label{fig:codec_auc}}
  \caption[CoDeC scores and AUC across evaluated models]{Exploratory four-dataset CoDeC evaluation (Section~\ref{sec:decoder_protocol}). \textbf{(a)}~Mean contamination scores on datasets designated as \emph{Seen} or \emph{Unseen}. \textbf{(b)}~Corresponding seen-versus-unseen separation AUC (25-point steps without ties).}
  \label{fig:codec}
\end{figure}

Table~\ref{tab:codec_large_models} and Figure~\ref{fig:codec} summarize our exploratory four-dataset CoDeC evaluation across the seven models in Table~\ref{tab:models}b. Our reproduction matches the original CoDeC behaviour on Pythia, the only family in this panel whose Pile training corpus is directly documented~\cite{gao2020pile, biderman2023pythia}. Seen scores lie between 71--75\%, unseen scores lie between 17--24\%, and AUC remains flat at 100\% across all three checkpoints (410M, 1.4B, and 12B). Within Pythia, therefore, these runs provide no evidence that CoDeC degrades with parameter count.

\noindent\textbf{Cross-family separation is smaller, non-monotonic, and confounded.}
Outside Pythia (where the seen--unseen gap spans 47--58 percentage points), both raw CoDeC scores and the separation margin shrink sharply (Table~\ref{tab:codec_large_models} and Figure~\ref{fig:codec_scores}). Across davinci-002, Nemotron-4-340B, and Llama-3.1-405B, AUC drops to 75\% (Figure~\ref{fig:codec_auc}) and the seen--unseen gap narrows to 3.5--12.5 points. Llama-3.1-70B inverts the expected ordering at 25\% AUC. We keep this inversion rather than discarding it as an anomaly. Within Llama-3.1, AUC rises from 25\% at 70B to 75\% at 405B, so separation is not monotonic with scale. Because two datasets per class yield only four cross-class comparisons, AUC moves in coarse 25-point steps without ties. Even so, dropping from 100\% to 75\% means one pairwise ranking reverses and no single threshold separates the four datasets, reducing off-the-shelf usefulness alongside the collapsed score margin.

\noindent\textbf{Low absolute scores, confounds, and weaker separation outside Pythia.}
On Llama-3.1-70B and Llama-3.1-405B, both designated seen and unseen scores fall to 2--9\% (Table~\ref{tab:codec_large_models}). Because $S_{\mathrm{CoDeC}}$ counts the \emph{fraction} of target examples whose mean token log-likelihood drops when in-context samples are added, a low score means negative shifts occur rarely rather than being small in size. Alongside stronger in-context learning~\cite{brown2020language, wei2022emergent}, two confounds remain in our four-dataset panel. The \emph{seen} labels outside Pythia are probable rather than verified from open training corpora, and the seen sets are natural-language web text whereas the unseen sets are competitive code and graduate Q\&A. Taken together, our results show that CoDeC weakens as a separator on the evaluated non-Pythia models, while leaving causal attribution bounded by these confounds (Section~\ref{sec:discussion_conclusion} compares this with the original CoDeC paper). A definitive assessment will require controlled future studies on models pretrained or post-trained with explicitly known included and excluded data.

\begin{tcolorbox}[emserq]
\textbf{RQ2.}~\emph{How consistently does the generation-side CoDeC probe separate its designated datasets across models?}\\[3pt]
\textbf{Clean separation on Pythia does not transfer consistently to our other evaluated models, though confounds bound causal attribution.} Within Pythia (verified Pile membership), AUC stays at 100\% with a 47--58 point gap from 410M to 12B. Outside Pythia, the seen--unseen gap drops to 12.5 points on davinci-002 and narrows to 3.5--5.5 points on Nemotron-4-340B and Llama-3.1-405B (AUC 75\%, so no single threshold cleanly separates the four datasets), while Llama-3.1-70B inverts to 25\% AUC. Overall, CoDeC weakens on the evaluated non-Pythia models, though coarse four-pair AUC, probable seen labels, and domain mismatch limit causal attribution. A definitive test will require controlled future runs on models pretrained or post-trained with explicitly known included and excluded data.
\end{tcolorbox}

\begin{figure}[p]
\centering
\includegraphics[width=\linewidth,height=0.78\textheight,keepaspectratio]{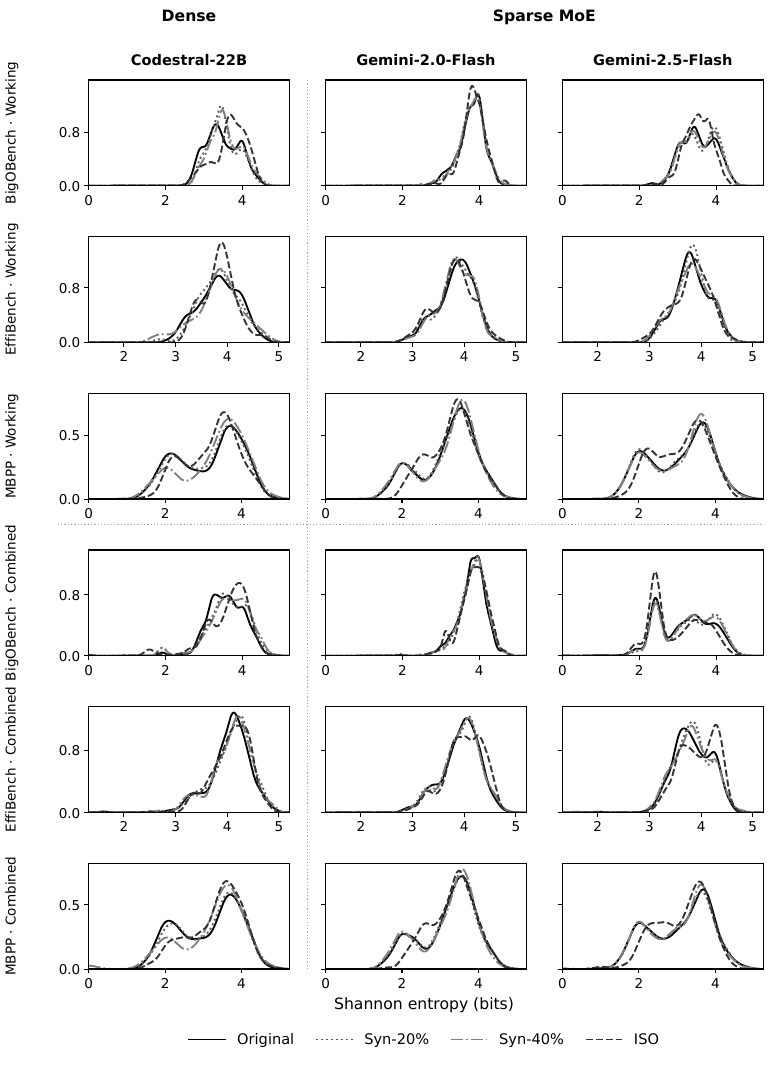}
\caption[Three-model dynamic opcode-entropy distributions (KDE)]{Dynamic Python opcode-entropy distributions (KDE) for Codestral-22B, Gemini-2.0-Flash, and Gemini-2.5-Flash on the validated cohorts, grouped by Dense and Sparse MoE architecture. Top three rows (\textit{Working}) show passing replays, and bottom three (\textit{Combined}) include failing nonempty traces (tracing protocol in Section~\ref{sec:opcode_protocol}).}\label{fig:entropy}
\end{figure}

\begin{figure}[!htbp]
\centering
\includegraphics[width=\linewidth,height=0.76\textheight,keepaspectratio]{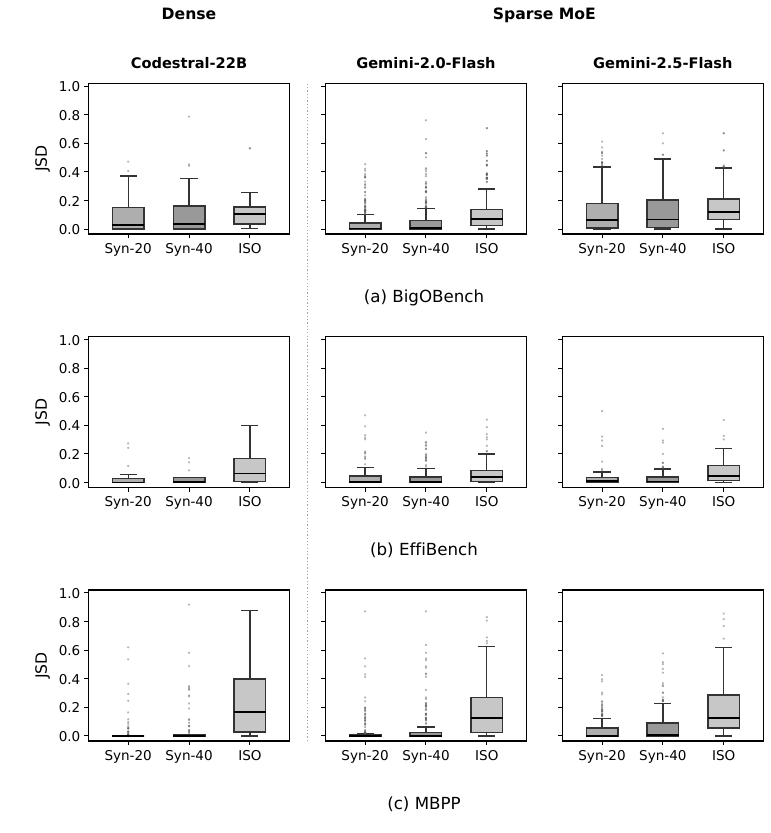}
\caption[Three-model per-problem dynamic opcode Jensen-Shannon divergence]{Per-problem dynamic opcode Jensen-Shannon divergence (base-2) relative to \textsc{Original} for Codestral-22B, Gemini-2.0-Flash, and Gemini-2.5-Flash on the validated cohorts, where lower values indicate closer runtime opcode profiles. Each pair requires passing replays in both conditions over shared tests (exact \textsc{Iso} counts $N$ in Table~\ref{tab:jsd_summary}, protocol and analysis in Sections~\ref{sec:opcode_protocol} and~\ref{sec:res_opcode_analysis}).}\label{fig:jsd}
\end{figure}

\subsection{Representational Load, Correctness, and Dynamic Execution Profiles}\label{sec:res_repload}

To answer RQ3 cleanly, we separate behavioral correctness from runtime execution structure. RQ3a measures pass@1 drops under the composed I/O contract, and RQ3b examines how runtime opcode profiles and executed instruction counts behave across passing and failing runs (alongside complexity controls, saved code examples, and our source-level failure audit). Section~\ref{sec:res_rq4} then synthesizes all findings to address RQ4.

\subsubsection{Performance Under Full and One-Sided I/O Contracts}\label{sec:res_iso_bottleneck}

Adding the full \textsc{Iso} contract lowers pass@1 across every model and benchmark (Tables~\ref{tab:passk_bigo}--\ref{tab:passk_mbpp}). Across sparse MoE Gemini, undisclosed API, and mid-to-large open-weight dense models, Full~\textsc{Iso} commonly trims pass@1 by roughly 10 to 40 percentage points, while smaller dense models fall to single-digit pass rates.

\noindent\textbf{One-sided partial contracts show unequal, task-dependent pass@1 drops.}
Splitting the contract into \textsc{In-only} ($f \circ E_X^{-1}$) and \textsc{Out-only} ($E_Y \circ f$) shows that applying either half of the transform lowers pass@1 across our eleven models, with the relative gap varying by model and benchmark (Tables~\ref{tab:passk_bigo}--\ref{tab:passk_mbpp}). On MBPP (Table~\ref{tab:passk_mbpp}), for example, Gemini-2.0-Flash moves from 84.5\% on \textsc{Original} to 72.7\% under \textsc{In-only} and 62.6\% under \textsc{Out-only} (near its 61.9\% Full-\textsc{Iso} score), whereas on BigOBench (Table~\ref{tab:passk_bigo}) it scores 56.5\% under \textsc{In-only} and 63.9\% under \textsc{Out-only}. Across Tables~\ref{tab:passk_bigo}--\ref{tab:passk_mbpp}, observed \textsc{Out-only} scores sit below \textsc{In-only} in most rows, though we treat this ordering strictly as a descriptive pattern reflecting unequal contract difficulty rather than a uniform mechanism.

A shared-suite sensitivity check on BigOBench (Supplementary Material, Table~S2) confirms that scoring \textsc{Original} on the exact public/private tests used for \textsc{Iso} raises \textsc{Original} pass@1 by 0.8--2.3 percentage points across Codestral-22B, Gemini-2.0-Flash, and Gemini-2.5-Flash, leaving Full-\textsc{Iso} losses slightly larger (for example, widening Gemini-2.0-Flash from 14.7 to 17.0 points). Similarly, excluding flagged Boolean and quoted-string numeric-span records on MBPP (192 of 241 tasks) and Boolean records on EffiBench (300 of 322 tasks) leaves substantial Full-\textsc{Iso} losses across all three models, with MBPP drops of 16.4--30.8 points and EffiBench drops of 9.0--23.8 points (all 95\% CIs well below zero, Supplementary Material, Table~S3).

\begin{tcolorbox}[emserq]
\textbf{RQ3a.}~\emph{How does the I/O contract affect pass@1 performance?}\\[3pt]
\textbf{The composed contract lowers pass@1 across every evaluated model, often steeply, reflecting the added difficulty of the I/O wrapper.} Under Full~\textsc{Iso}, pass@1 drops by 13.7--31.5 points across the three benchmarks for sparse MoE Gemini-2.0-Flash and Gemini-2.5-Flash, and by 9.3--39.5 points across open-weight dense 22B--70B models, while smaller dense models fall to single-digit pass rates. One-sided partial contracts (\textsc{In-only} and \textsc{Out-only}) also reduce pass@1 with descriptive model- and task-dependent differences, pointing to unequal contract difficulty rather than a uniform internal mechanism.
\end{tcolorbox}

\subsubsection{Dynamic Opcode Profiles, Execution Complexity, and Source-Level Audit}\label{sec:res_opcode_analysis}

Treating a code LLM as a black box $A \to B$ invites reading a sharp pass@1 drop under $A \to A'$ as a lookup failure where the model abandons its solution once the prompt looks unfamiliar. To test whether transformed outputs $B'$ instead keep structured computation while adapting to the new interface, we analyze executed Python bytecode traces across our traced models (Section~\ref{sec:opcode_protocol}), so measurements reflect runtime instructions rather than unexecuted scaffolding.

\noindent\textbf{Passing runtime profiles track Original closely on compute-heavy tasks despite steep pass@1 losses.}
Figure~\ref{fig:jsd} and Table~\ref{tab:jsd_summary} compare passing-pair dynamic JSD on the validated cohorts across dense Codestral-22B and sparse MoE Gemini-2.0-Flash and Gemini-2.5-Flash.

Even when Full~\textsc{Iso} cuts pass@1 heavily, passing execution profiles remain compact on compute-heavy benchmarks (Table~\ref{tab:jsd_summary}), with EffiBench medians staying between 0.036 and 0.064 and BigOBench medians between 0.072 and 0.120 across all three models. On short-function MBPP, medians rise to 0.125--0.167, where boundary decode/encode instructions represent a larger share of total execution. Passing synonym runs stay closer to \textsc{Original} at runtime than passing \textsc{Iso} runs in all 9 model--benchmark cells (Figure~\ref{fig:jsd}), with near-zero medians across MBPP and EffiBench. All three models follow the same benchmark ordering, shifting least on EffiBench and most on MBPP, consistent with wrapper amortization on heavier computations.

\noindent\textbf{Dynamic entropy profiles contrast smooth shifts with distinct failure-trace modes.}
Figure~\ref{fig:entropy} compares per-completion dynamic entropy across \textsc{Original}, \textsc{Iso}, and synonym runs for the three displayed models, placing all complete passing-replay rows (\textit{Working}) above all nonempty uncensored trace rows (\textit{Combined}). On Gemini-2.0-Flash, \textit{Working} and \textit{Combined} densities keep aligned shapes with smooth shifts across BigOBench, EffiBench, and MBPP. By contrast, \textit{Combined} exposes altered failure-trace profiles hidden by pass@1 alone. Gemini-2.5-Flash develops a lower-entropy peak near 2.3 bits on BigOBench \textit{Combined}, while Codestral-22B visibly reshapes both BigOBench and MBPP under \textsc{Iso} (compressing the lower-entropy MBPP peak around 2 bits). Because these densities pool tasks across differing passing subsets, aggregate shapes summarize runtime opcode concentration rather than classifying per-task algorithmic identity or abandonment.

\begin{figure}[!htbp]
  \centering
  \includegraphics[width=\linewidth]{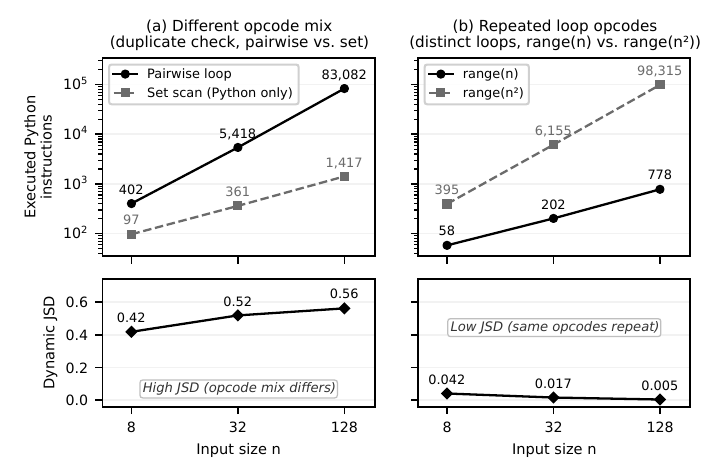}
  \caption[Calibrating executed instruction counts against dynamic opcode JSD]{Calibration controls showing how executed Python instruction counts (top) complement normalized dynamic JSD (bottom, as measured in Figure~\ref{fig:jsd}) across input sizes $n\in\{8,32,128\}$. \textbf{(a)}~Duplicate detection comparing pairwise checks against a \texttt{set}-based scan (native C \texttt{set} internals uncounted), where different instruction mixes keep dynamic JSD high as counts diverge. \textbf{(b)}~Distinct \texttt{range($n$)} and \texttt{range($n^2$)} loops, where repeating similar loop opcodes drives counts apart while normalized dynamic JSD shrinks near zero.}\label{fig:complexity_controls}
\end{figure}

\noindent\textbf{Calibrating dynamic opcodes and execution complexity.}
Three controlled pairs in Python 3.14.10 clarify what Figure~\ref{fig:jsd}'s normalized dynamic JSD detects and where executed instruction counts are needed alongside it. First, adding an unused helper function raises static JSD (0.124) while dynamic JSD stays at 0.000, confirming that runtime tracing ignores unexecuted scaffolding. Second, on a same-task duplicate-detection control (Figure~\ref{fig:complexity_controls}a), switching from quadratic pairwise checks to a linear \texttt{set}-based scan (excluding native C \texttt{set} internals) changes both executed Python counts and the opcode mix, keeping dynamic JSD high (mean 0.499). Third, comparing two distinct loops, \texttt{range($n$)} and \texttt{range($n^2$)} (Figure~\ref{fig:complexity_controls}b), increases executed counts up to 126.4$\times$ while normalized dynamic JSD falls to 0.005 because the same loop opcodes repeat. Normalized JSD therefore tracks shifts in instruction mix, whereas pairing it with executed instruction counts catches large repetition growth that normalization divides out.

\noindent\textbf{Concrete saved-model examples and wrapper attribution.}
The comparison box below shows two retained MBPP pairs from Codestral-22B alongside a third attribution case (task~12), illustrating how dynamic JSD and instruction counts respond to both strategy changes and wrapper overhead. On MBPP task~96 (\texttt{divisor}), both conditions run the same square-root divisor loop, and \textsc{Iso} adds only 10 boundary decode/encode instructions per test. Because the loop dominates runtime, dynamic JSD stays near zero (0.005). On MBPP task~116 (\texttt{tuple\_to\_int}), \textsc{Original} joins stringified digits in 10 Python instructions whereas \textsc{Iso} switches to an arithmetic accumulation loop taking 51 instructions, pushing dynamic JSD to 0.838 and flagging a genuine strategy change. Conversely, on MBPP task~12 (\texttt{sort\_matrix}), both conditions call \texttt{builtins.sorted(..., key=sum)} once per test. Because \texttt{sorted} runs in C, \textsc{Original} executes only 6 Python instructions per test, whereas \textsc{Iso}'s nested list comprehensions to decode and re-encode the matrix account for 255 of its 263 Python instructions, driving dynamic JSD to 0.850 even though the sorting call is unchanged. High JSD can therefore reflect either an algorithmic rewrite (task~116) or heavy Python wrapper work around a short built-in call (task~12), so it cannot act as an automatic complexity classifier.

\begin{tcolorbox}[
  emseframe,
  left=4pt, right=4pt, top=4pt, bottom=4pt,
  fonttitle=\footnotesize\bfseries,
  title={Retained MBPP examples from Codestral-22B (5/5 identical passing completions per condition)}
]
\scriptsize
\noindent\textbf{Low divergence: MBPP Task 96 (\texttt{divisor}), dynamic JSD = 0.005 (static 0.009, 60$\to$70, 68$\to$78, 61$\to$71 instr.)}\\[2pt]
\begin{minipage}[t]{0.485\linewidth}
\textit{Original}
\begin{lstlisting}[style=pyboxbw]
def divisor(n):
    count = 0
    for i in range(1, int(n**0.5) + 1):
        if n % i == 0:
            if n // i == i:
                count += 1
            else:
                count += 2
    return count
\end{lstlisting}
\end{minipage}\hfill
\begin{minipage}[t]{0.485\linewidth}
\textit{Full Iso ($x' = 2x - 94$)}
\begin{lstlisting}[style=pyboxbw]
def divisor(x):
    x = (x + 94) // 2
    count = 0
    for i in range(1, int(x**0.5) + 1):
        if x % i == 0:
            if x // i == i:
                count += 1
            else:
                count += 2
    return (count * 2 - 94)
\end{lstlisting}
\end{minipage}

\panelrule

\noindent\textbf{High divergence (strategy change): MBPP Task 116 (\texttt{tuple\_to\_int}), dynamic JSD = 0.838 (static 0.566, 10$\to$51 instr.)}\\[2pt]
\begin{minipage}[t]{0.485\linewidth}
\textit{Original}
\begin{lstlisting}[style=pyboxbw]
def tuple_to_int(t):
    return int(''.join(map(str, t)))
\end{lstlisting}
\end{minipage}\hfill
\begin{minipage}[t]{0.485\linewidth}
\textit{Full Iso ($x' = 2x - 94$)}
\begin{lstlisting}[style=pyboxbw]
def tuple_to_int(t):
    result = 0
    for i in t:
        result = result * 10 + (i + 94) // 2
    return 2 * result - 94
\end{lstlisting}
\end{minipage}
\end{tcolorbox}

\noindent\textbf{Source-level failure audit on retained MBPP (Gemini-2.0-Flash).}\label{sec:res_source_audit}
Because Figure~\ref{fig:jsd} and Table~\ref{tab:jsd_summary} require passing replays in both conditions, they describe runtime behavior when models succeed rather than directly diagnosing failing \textsc{Iso} completions. To test how often failing perturbed programs preserve working task computation, applying Section~\ref{sec:source_audit} reproduces every selected pass and failure, and every reported repair passes all saved tests. The summary box below gives the complete mutually exclusive breakdown of all 20 sampled \textsc{Iso} failures and all eligible synonym failures alongside all-five-\textsc{Original}-pass subgroup counts. For \textsc{Iso}, I/O-boundary repairs leave the perturbed computation intact (such as task 262 omitting split-index decoding and task 446 omitting output encoding, Section~\ref{sec:case_woodall}). Two of those 10 boundary repairs (tasks 68 and 72) involve Boolean-return expectations where the archived prompt lacks an explicit Boolean exemption (Section~\ref{sec:iso_protocol}), leaving 8 non-Boolean decode, encode, or type-guard fixes. The remaining \textsc{Iso} cases involve core computation or task-logic errors, tasks with numeric text whose string-token rule is underspecified, or output rounding already required by \textsc{Original}. Involvement of an underspecified contract does not by itself prove that wording ambiguity caused each failure, so we report those cases separately rather than treating them as unequivocal model errors. Verified repairs rather than opcode distance establish interface preservation without implying identical algorithms (task 308 uses sorting instead of heap top-\textit{k}).

\begin{tcolorbox}[
  emseframe,
  left=5pt, right=5pt, top=4pt, bottom=4pt,
  fonttitle=\footnotesize\bfseries,
  title={Source-level failure audit: Gemini-2.0-Flash on retained MBPP (241 tasks)}
]
\scriptsize
{\centering
\setlength{\tabcolsep}{4pt}
\resizebox{\linewidth}{!}{%
\begin{tabular}{@{}lrrl@{}}
\toprule
Condition & Aud./Elig. & All-5 & Audit summary (all-5 \textsc{Original} subgroup in parentheses) \\
\midrule
\textsc{Iso} & 20 / 66 & 19 & 10 I/O-boundary repairs (9, incl.\ 2 Boolean-return); 5 core/task logic (5); \\
 & & & 4 numeric-text ambiguity (4); 1 output precision (1) \\
\addlinespace[2pt]
\textsc{Syn-20\%} & 12 / 12 & 8 & 1 output representation (0); 1 input normalization (1); \\
 & & & 1 changed literal (1); 9 computation/output (6) \\
\addlinespace[2pt]
\textsc{Syn-40\%} & 17 / 17 & 16 & 4 boundary/output rep. (4); 11 computation/output (10); \\
 & & & 2 incomplete output (2) \\
\bottomrule
\end{tabular}
}\par}

\vspace{3pt}\noindent
\textit{Note:} One passing \textsc{Original} and one failing perturbed completion selected uniformly per eligible task/condition (seed 20261126, tasks recur across conditions). Counts are conditional on eligibility and do not decompose net pass@1 loss or generalize across models.
\end{tcolorbox}

Across the audited synonym tasks (one selected failure per eligible task), computation errors predominate alongside targeted contract rescues. The sole \textsc{Syn-20\%} output-representation rescue falls outside the all-five subgroup, while all four \textsc{Syn-40\%} rescues fall within it. In \textsc{Syn-20\%} task 172, the prompt changes \texttt{'std'} to \texttt{'std '} (trailing space) while saved tests remain unchanged, a target/oracle mismatch rather than an interface error, and other failing prompts distort mathematical wording (for example, ``odd'' to ``rummy''/``left'' in task 267). In this single-model audit of selected failures, \textsc{Iso} failures span I/O-boundary repairs (including two Boolean-ambiguity cases), core task-logic errors, numeric-text ambiguity, and preexisting output rounding (see summary box), whereas synonym drops mix computation errors, contract slips, and shifted meanings. Memorization remains uncertain because repaired code may still be memorized.

\begin{tcolorbox}[emserq]
\textbf{RQ3b.}~\emph{How do dynamic opcode profiles change under the contract?}\\[3pt]
\textbf{Under the full two-sided I/O contract, passing runtime opcode profiles stay close to Original behavior on compute-heavy tasks despite steep pass@1 drops, while combined traces expose altered failure modes.} Even when applying the transform to both inputs and outputs cuts pass@1 heavily, passing runtime distributions shift little on compute-heavy benchmarks (EffiBench medians 0.036--0.064 and BigOBench 0.072--0.120), while short-function MBPP shows larger shifts (0.125--0.167) under the same wrapper. Including failing traces reveals distinct failure modes hidden by pass@1 alone, such as Gemini-2.5-Flash developing a lower-entropy peak on BigOBench and Codestral-22B reshaping both BigOBench and MBPP under \textsc{Iso}. Because normalized opcode profiles do not prove algorithmic identity on their own, we pair them with controlled instruction-count checks (Figure~\ref{fig:complexity_controls}) and direct program inspection, which verify retained core task logic behind interface errors in the inspected failing runs.
\end{tcolorbox}

\subsection{Linking Performance Drops to Memorization}\label{sec:res_rq4}

Across Sections~\ref{sec:res_encoder}--\ref{sec:res_repload}, our results give one clear answer to RQ4. Pass@1 drops under lexical or I/O perturbations do not justify inferring memorization on their own.

If a pass-rate drop under a changed prompt ($A \to A'$) happened simply because the model lost access to a memorized solution ($B$), we would expect the model to lose the underlying algorithm once the prompt looks unfamiliar. Instead, our measurements show a different pattern across three lines of evidence. First, input-side synonym losses mix several causes beyond recall. Small drops on sparse MoE Gemini models ($\leq 5.4$ points) fit either memorization or generalization, while larger drops on open-weight dense models include invalid Python syntax, formatting and code-extraction slips, token-limit cutoffs, and altered wording (Section~\ref{sec:res_encoder}). Meanwhile, our CoDeC evaluation (Section~\ref{sec:res_decoder}) shows that likelihood-based separation weakens on our evaluated non-Pythia models, pointing to the need for controlled future studies on models with known training exposure.

Second, under I/O isomorphisms, the composed contract $g = E_Y \circ f \circ E_X^{-1}$ adds decoding, arithmetic, and output-formatting work that is part of the tested task. Large Full-\textsc{Iso} drops reflect added compositional and operational demands rather than an isolated lookup miss.

Third, retained core logic and stable runtime behavior coexist with steep pass@1 drops. On compute-heavy benchmarks where Full \textsc{Iso} cuts pass@1 heavily, passing runtime profiles stay close to \textsc{Original} (Section~\ref{sec:res_opcode_analysis}). Inspected programs confirm this retention directly at the code level. MBPP task~96 keeps the same divisor-counting loop with a thin I/O wrapper, MBPP task~446 keeps the exact counting loop while omitting output encoding on its return line (Section~\ref{sec:case_woodall}), and our MBPP Full-\textsc{Iso} audit shows that many inspected failures retain working computation behind I/O-boundary errors alongside task-logic and contract-ambiguity cases (Section~\ref{sec:res_opcode_analysis}). At the same time, neither close runtime profiles nor boundary fixes prove that memorization is absent, because a recalled algorithm can still be wrapped inside an encode/decode contract and task-level training exposure remains unknown. Pass@1 is therefore a starting signal that must be paired with program inspection and direct training-exposure evidence rather than read as a memorization verdict on its own.

\begin{tcolorbox}[emserq]
\textbf{RQ4.}~\emph{Do the observed perturbation-induced performance drops justify inferring memorization?}\\[3pt]
\textbf{No. Bare pass@1 drops under lexical or I/O perturbations do not justify a memorization diagnosis without independent exposure evidence.} If a pass-rate drop under a transformed prompt ($A \to A'$) were caused simply by losing access to a memorized solution ($B$), we would expect the model to lose the underlying algorithm once the prompt looks unfamiliar. Instead, passing runtime profiles remain close to the original computation on compute-heavy tasks, and inspected failing programs often preserve the core task logic while breaking on interface compliance, type conversion, formatting, or syntax. Together with the added work of the I/O contract and the mixed causes behind synonym failures, these results show that pass@1 is only a starting signal and cannot diagnose memorization on its own (just as retained logic cannot rule out memorization without verified training-data exposure).
\end{tcolorbox}

\begin{table}[!htbp]
\centering\scriptsize
\caption[Three-model Full-Iso dynamic opcode JSD measurements]{Full-Iso dynamic opcode JSD measurements (Python 3.14.10 candidate execution traces over shared test workloads, using public/private tests on BigOBench) for Codestral-22B, Gemini-2.0-Flash, and Gemini-2.5-Flash on the validated cohorts (621 BigOBench, 322 EffiBench, 241 MBPP). Each pair requires at least one complete passing replay in both \textsc{Original} and \textsc{Iso}. Here $N$ is the number of eligible passing pairs, and near zero denotes $\mathrm{JSD}\leq 0.01$.}\label{tab:jsd_summary}
\setlength{\tabcolsep}{3.5pt}
\renewcommand{\arraystretch}{1.05}
\begin{tabular}{@{}lllrrrrr@{}}
\toprule Dataset & Model & Arch. & Cohort & $N$ & Median & 90th pct. & $\leq0.01$ (\%) \\
\midrule
\multirow{3}{*}{BigO}
  & Codestral-22B       & Dense & 621         & 50  & 0.107 & 0.236 & 8.0  \\
  \addlinespace[1.5pt]
  & Gemini-2.0-Flash    & MoE   & 621         & 313 & 0.072 & 0.321 & 15.3 \\
  & Gemini-2.5-Flash    & MoE   & 621         & 182 & 0.120 & 0.365 & 7.1  \\
\midrule
\multirow{3}{*}{Effi}
  & Codestral-22B       & Dense & 322         & 24  & 0.064 & 0.244 & 25.0 \\
  \addlinespace[1.5pt]
  & Gemini-2.0-Flash    & MoE   & 322         & 98  & 0.036 & 0.163 & 27.6 \\
  & Gemini-2.5-Flash    & MoE   & 322         & 48  & 0.043 & 0.212 & 18.8 \\
\midrule
\multirow{3}{*}{MBPP}
  & Codestral-22B       & Dense & 241         & 108 & 0.167 & 0.611 & 22.2 \\
  \addlinespace[1.5pt]
  & Gemini-2.0-Flash    & MoE   & 241         & 154 & 0.125 & 0.475 & 18.8 \\
  & Gemini-2.5-Flash    & MoE   & 241         & 137 & 0.127 & 0.435 & 12.4 \\
\bottomrule
\end{tabular}
\end{table}

\section{Ablation Studies}\label{sec:ablations}

We run two targeted ablation studies. The first tests whether brittleness generalizes beyond affine transforms, and the second controls for prompt-length confounds.

\subsection{Alternative Isomorphism Families}\label{sec:ablation_iso}

\begin{table}[!htbp]
\caption[Pass@1 (\%) and 95\% bootstrap CIs under alternative isomorphism families]{Pass@1 (\%) and 10,000-replicate 95\% percentile bootstrap CIs under alternative isomorphism families on the common cohort (577 BigOBench records across 281 problem IDs, 293 EffiBench, and 240 MBPP). \textsc{Orig} shows pass@1 (\%) with per-score CIs, and other columns show pass@1 (\%) with relative change above the paired condition-minus-\textsc{Original} difference (pp) and paired CI. Original and Affine (Full~\textsc{Iso}) use this shared subset.}\label{tab:ablation_iso}
\fontsize{6.3pt}{7.3pt}\selectfont
\renewcommand{\ci}[2]{\begin{tabular}[c]{@{}r@{}}#1\\[-1.0pt]{\fontsize{5.0pt}{5.6pt}\selectfont\color{black!75}#2}\end{tabular}}
\setlength{\tabcolsep}{1.5pt}
\renewcommand{\arraystretch}{1.22}
\centering
\begin{tabular}{@{}ll r rrr@{}}
\toprule
 & & \multicolumn{1}{c}{\textbf{Score (\%)}} & \multicolumn{3}{c}{\textbf{Score (Rel.) / Paired $\Delta$ pp [95\% CI]}} \\
\cmidrule(lr){3-3}\cmidrule(lr){4-6}
\textbf{Data} & \textbf{Model} & \textbf{Orig} & \textbf{Affine} & \textbf{Base} & \textbf{Cubic} \\
\midrule
\multirow{3}{*}{BigO}
  & gemini-2.0-flash           & \ci{67.5}{[62.2,72.9]} & \ci{54.1 ({-}20\%)}{$-$13.4 [$-$18.9,$-$8.0]} & \ci{59.5 ({-}12\%)}{$-$8.0 [$-$12.7,$-$3.3]} & \ci{54.9 ({-}19\%)}{$-$12.6 [$-$17.7,$-$7.5]} \\
  & Codestral-22B-v0.1         & \ci{23.7}{[18.8,28.8]} & \ci{13.2 ({-}44\%)}{$-$10.5 [$-$15.2,$-$5.9]} & \ci{14.8 ({-}38\%)}{$-$8.9 [$-$13.6,$-$4.1]} & \ci{12.2 ({-}49\%)}{$-$11.5 [$-$16.8,$-$6.3]} \\
  & Qwen2.5-Coder-32B-Instruct & \ci{31.1}{[25.9,36.2]} & \ci{19.2 ({-}38\%)}{$-$11.9 [$-$16.9,$-$6.9]} & \ci{20.7 ({-}33\%)}{$-$10.4 [$-$14.3,$-$6.6]} & \ci{17.9 ({-}42\%)}{$-$13.2 [$-$17.6,$-$8.9]} \\
\midrule
\multirow{3}{*}{Effi}
  & gemini-2.0-flash           & \ci{58.0}{[52.6,63.4]} & \ci{33.4 ({-}42\%)}{$-$24.5 [$-$30.0,$-$19.0]} & \ci{35.9 ({-}38\%)}{$-$22.0 [$-$27.2,$-$17.0]} & \ci{43.5 ({-}25\%)}{$-$14.4 [$-$19.6,$-$9.4]} \\
  & Codestral-22B-v0.1         & \ci{21.2}{[16.7,26.0]} & \ci{11.3 ({-}47\%)}{$-$9.9 [$-$14.3,$-$5.5]} & \ci{13.3 ({-}37\%)}{$-$7.9 [$-$11.9,$-$4.2]} & \ci{9.7 ({-}54\%)}{$-$11.5 [$-$16.7,$-$6.4]} \\
  & Qwen2.5-Coder-32B-Instruct & \ci{41.4}{[35.8,47.0]} & \ci{19.8 ({-}52\%)}{$-$21.6 [$-$27.6,$-$15.8]} & \ci{24.7 ({-}40\%)}{$-$16.7 [$-$21.6,$-$11.9]} & \ci{18.8 ({-}55\%)}{$-$22.6 [$-$28.3,$-$16.9]} \\
\midrule
\multirow{3}{*}{MBPP}
  & gemini-2.0-flash           & \ci{84.4}{[79.8,88.8]} & \ci{62.0 ({-}27\%)}{$-$22.4 [$-$28.0,$-$16.9]} & \ci{69.7 ({-}17\%)}{$-$14.8 [$-$19.9,$-$9.8]} & \ci{63.8 ({-}24\%)}{$-$20.6 [$-$26.1,$-$15.0]} \\
  & Codestral-22B-v0.1         & \ci{75.4}{[69.8,80.7]} & \ci{46.8 ({-}38\%)}{$-$28.6 [$-$34.4,$-$22.9]} & \ci{56.2 ({-}25\%)}{$-$19.2 [$-$24.6,$-$14.0]} & \ci{43.1 ({-}43\%)}{$-$32.3 [$-$38.3,$-$26.3]} \\
  & Qwen2.5-Coder-32B-Instruct & \ci{84.5}{[80.0,88.8]} & \ci{45.0 ({-}47\%)}{$-$39.5 [$-$45.8,$-$33.2]} & \ci{51.6 ({-}39\%)}{$-$32.9 [$-$38.8,$-$27.0]} & \ci{43.8 ({-}48\%)}{$-$40.7 [$-$47.7,$-$33.4]} \\
\botrule
\end{tabular}
\end{table}

To test whether the brittleness generalizes beyond affine transforms, we ablate with two alternative bijection families targeting distinct representational axes.

\begin{enumerate}
\item \textbf{Base conversion:} On domain $\mathbb{Z}$, we write $|n|$ in canonical decimal digits $d_k\cdots d_0$, interpret those digits in base 16, and retain the sign, giving $T(n)=\operatorname{sgn}(n)\sum_{i=0}^{k}d_i16^i$ for $n\neq 0$ and $T(0)=0$. For example, $T(25)=37$ and $T(-25)=-37$. Every decimal digit is valid in base 16, whereas any base below 10 would require restricting the input digits. The image consists of signed integers whose canonical base-16 digits lie in $\{0,\ldots,9\}$, and the inverse is defined on that image by reading its hexadecimal digits in base 10. This replaces affine inversion with numeral-system interpretation.
\item \textbf{Cubic polynomials:} For fixed $c\in\mathbb{Z}$, $T_c(x)=x^3+c$ maps $\mathbb{Z}$ bijectively onto $\{x^3+c : x\in\mathbb{Z}\}$, with injectivity guaranteed by strict monotonicity and inverse $T_c^{-1}(z)=\sqrt[3]{z-c}$ defined as the unique integer root on that image. Because the released implementation pairs a floating-point estimate with a local exact-cube check, reliable inversion also depends on numerical range. The generator samples $c$ uniformly from $\{-50,\ldots,50\}$, and the archived runs use $c=31$.
\end{enumerate}

\noindent Table~\ref{tab:ablation_iso} reports pass@1 across the three bijection families on their common validated cohort. All three families cut pass@1 sharply across all three evaluated models and every benchmark, confirming that brittleness is not specific to affine arithmetic or a single model family. Relative difficulty depends on both model and benchmark. For both dense models (Codestral-22B and Qwen2.5-Coder-32B), base conversion produces the mildest drop and cubic the steepest on every dataset (for example, Qwen loses 40\% under base versus 55\% under cubic on EffiBench). For Gemini-2.0-Flash, by contrast, both base conversion and cubic drop less than affine on every benchmark, with cubic dropping least on EffiBench (25\% vs.~38\% for base) and base dropping least on MBPP and BigOBench. Numerical range, parsing overhead, and task structure can all affect difficulty, and our experiments do not vary those factors independently.

\subsection{Prompt Length as a Confound}\label{sec:ablation_length}

\begin{table}[!htbp]
\caption[Pass@1 (\%) and 95\% bootstrap CIs under dead-code insertion]{Pass@1 (\%) and 10,000-replicate 95\% percentile bootstrap CIs under dead-code insertion controlling for prompt length on the validated cohort (621 BigOBench across 302 problem IDs and 241 MBPP records). \textsc{Orig} shows pass@1 (\%) with per-score CIs, and other columns show pass@1 (\%) with relative change above the paired condition-minus-\textsc{Original} difference (pp) and paired CI. Dead-code blocks provide a limited length control, and exact final token matching and contextual inertness were not verified.}\label{tab:ablation_length}
\fontsize{7.2pt}{8.4pt}\selectfont
\renewcommand{\ci}[2]{\begin{tabular}[c]{@{}r@{}}#1\\[-0.8pt]{\fontsize{5.8pt}{6.4pt}\selectfont\color{black!75}#2}\end{tabular}}
\setlength{\tabcolsep}{3.5pt}
\renewcommand{\arraystretch}{1.22}
\centering
\begin{tabular}{@{}ll r rr@{}}
\toprule
 & & \multicolumn{1}{c}{\textbf{Score (\%)}} & \multicolumn{2}{c}{\textbf{Score (Rel.) / Paired $\Delta$ pp [95\% CI]}} \\
\cmidrule(lr){3-3}\cmidrule(lr){4-5}
\textbf{Data} & \textbf{Model} & \textbf{Orig} & \textbf{Iso} & \textbf{Dead Code} \\
\midrule
\multirow{3}{*}{BigO}
  & gemini-2.0-flash       & \ci{66.6}{[61.5,71.5]} & \ci{51.9 ({-}22\%)}{$-$14.7 [$-$20.0,$-$9.5]} & \ci{67.0 (+1\%)}{$+$0.4 [$-$2.2,$+$2.9]} \\
  & Codestral-22B-v0.1     & \ci{22.4}{[17.6,27.2]} & \ci{12.9 ({-}42\%)}{$-$9.4 [$-$14.2,$-$4.7]} & \ci{21.1 ({-}6\%)}{$-$1.3 [$-$3.6,$+$0.9]} \\
  & Llama-3.1-70B-Instruct & \ci{41.9}{[36.7,47.2]} & \ci{21.1 ({-}50\%)}{$-$20.8 [$-$25.5,$-$16.2]} & \ci{39.8 ({-}5\%)}{$-$2.1 [$-$4.2,$-$0.1]} \\
\midrule
\multirow{3}{*}{MBPP}
  & gemini-2.0-flash       & \ci{84.5}{[79.8,88.9]} & \ci{61.9 ({-}27\%)}{$-$22.6 [$-$28.1,$-$17.3]} & \ci{85.1 (+1\%)}{$+$0.7 [$-$1.5,$+$2.9]} \\
  & Codestral-22B-v0.1     & \ci{75.5}{[70.1,80.9]} & \ci{47.0 ({-}38\%)}{$-$28.5 [$-$34.9,$-$22.3]} & \ci{71.7 ({-}5\%)}{$-$3.8 [$-$7.5,$-$0.3]} \\
  & Llama-3.1-70B-Instruct & \ci{73.3}{[67.6,78.6]} & \ci{40.9 ({-}44\%)}{$-$32.4 [$-$38.7,$-$26.3]} & \ci{70.4 ({-}4\%)}{$-$2.9 [$-$6.6,$+$0.7]} \\
\botrule
\end{tabular}
\end{table}

The \textsc{Iso} condition appends an encoding contract to the prompt, making it longer. As a supporting prompt-length ablation rather than a central memorization probe, we insert syntactically valid no-op Python blocks sampled from a fixed ten-template pool of unused helpers, constants, and empty loops. Exact token matching and contextual inertness were not verified. Table~\ref{tab:ablation_length} compares dead-code insertion against full \textsc{Iso} on the validated cohort across three models. For Gemini-2.0-Flash, dead-code insertion leaves pass@1 nearly unchanged (+1\% on both benchmarks, with paired 95\% CIs spanning zero), whereas full \textsc{Iso} cuts pass@1 by 22--27\%. Codestral-22B and Llama-3.1-70B show modest observed dead-code losses of 4--6\% relative across BigOBench and MBPP, far smaller than their 38--50\% full-\textsc{Iso} losses on the same tasks. Because inert blocks do not match the instruction complexity or novelty of an encoding contract, this control cannot bound how much degradation comes from prompt length or isolate contract compliance.

\section{Discussion}\label{sec:discussion_conclusion}

\subsection{Contract Difficulty and Possible Mechanisms}
Input decoding and output encoding impose unequal arithmetic and formatting demands even on the same task. In Tables~\ref{tab:passk_bigo}--\ref{tab:passk_mbpp}, observed pass@1 differences between \textsc{In-only} and \textsc{Out-only} vary across models and benchmarks, with \textsc{Out-only} sitting lower in many rows while reversing for Gemini-2.0-Flash on BigOBench (Table~\ref{tab:passk_bigo}). We treat these differences descriptively as unequal contract difficulty rather than evidence of a uniform output bottleneck or fixed internal mechanism. As a hypothesis, sequential autoregressive generation~\cite{radford2019language} may make it harder to maintain encoded output formatting while emitting valid code~\cite{dziri2023faith}, but our experiments cannot separate that hypothesis from training-data distribution or instruction-following difficulty. Across our panel, because both Gemini-2.0-Flash~\cite{google2025gemini20card} and Gemini-2.5-Flash~\cite{geminiteam2025gemini25} are documented sparse MoE models with undisclosed total and active parameter counts, MoE architecture alone does not account for their differing pass@1 or opcode-divergence rankings. Likewise, dense Llama-3.1-70B-Instruct still drops 20.8--32.4 points under Full~\textsc{Iso} and 24.1 points on MBPP \textsc{Syn-40\%} (Tables~\ref{tab:passk_bigo}--\ref{tab:passk_mbpp}), showing that parameter scale, architecture, training data, and post-training interact in complex ways rather than following a single scale ladder.

\subsection{Representational Load, Practical Model Selection, and Software Engineering Implications}
The term ``generalization'' is used in very different ways in the code LLM literature. At one extreme, it can mean open-ended abstraction and skill acquisition on unfamiliar tasks, as targeted by reasoning benchmarks such as ARC-AGI~\cite{chollet2024arc, chollet2025arc}, or inventing novel algorithms. Our work does not study that form of open-ended generalization. At the other extreme, generalization can mean producing correct outputs on held-out inputs that were absent from training data. We study a point between these, measuring performance under an explicitly changed interface without assuming that the underlying task or transform was unseen during training. This connects to Chollet's distinction between memorized skill and adaptation~\cite{chollet2019measure}, though our numeric contracts test one narrow form of interface adaptation rather than broad developer-aware generalization. Pairing pass@1 with dynamic runtime opcode tracing, controlled complexity calibration (Figure~\ref{fig:complexity_controls}), and our targeted MBPP failure audit shows that steep pass-rate drops under $A \to A'$ can coexist with stable core execution on passing runs and retained core logic behind interface errors in inspected failures. Auditing training-data exposure remains vital for benchmark integrity, licensing, and privacy, yet from a capability standpoint, knowing whether a working answer was seen during pretraining still leaves open whether the model can adapt that solution when the interface changes.

These findings carry direct practical implications for software engineering and model selection. Unlike static benchmarks with fixed canonical prompts, developers using coding assistants and multi-step agent systems continually layer contracts on the fly. A real workflow may ask a model to read files, parse structured inputs, format JSON responses, invoke tools, and respect project-specific API wrappers while fixing a bug or refining a patch. In that setting, representational load is part of everyday engineering work. Selecting a model purely from standard Python benchmark scores can therefore be misleading. A smaller or cheaper model that solves standalone Python problems well may still fail reliably once extra formatting, parsing, or tool-interface rules are stacked onto the task. Although our experiments test self-contained Python functions under three numeric transform families rather than full repository agents, our cross-family results suggest that practitioners should weigh actual workflow and interface demands alongside model family, architecture, and capability when choosing between a smaller model and a larger or more capable one.

\subsection{Rethinking How Memorization Should Be Studied}
Our results suggest that studying memorization primarily through bare perturbation pass rates is unreliable. When a prompt moves from $A$ to $A'$, a simple lost-recall interpretation assumes that a steep pass@1 drop means the model lost the core solution $B$. Yet our dynamic runtime traces and inspected failing programs show that models can keep the underlying logic while failing at the added interface, formatting, or syntax. Treating that drop as a direct memorization verdict confuses task compliance under representational load with lost recall. At the same time, aggregate opcode curves pool tasks across models and cannot by themselves identify how many distinct algorithms exist for a given task, so task-level inspection remains necessary.

A deeper issue is that memorization behavior depends heavily on model-specific training history and architecture, which standard benchmark evaluations rarely account for. Controlled studies of grokking on small algorithmic tasks show that generalization can arrive long after a model has already fit its training examples~\cite{power2022grokking,nanda2023progress,liu2022towards}. While we do not claim that grokking occurred in our evaluated models, that phenomenon illustrates why both what datasets a model saw during training and how long it trained toward generalization matter when interpreting memorization. Across our panels, behavior shifts sharply by model family, architecture (dense versus sparse MoE), and post-training lineage. Carefully examining model cards and training disclosures (such as corpus composition, deduplication, training duration, and active architecture) is therefore important before drawing cross-model memorization claims, and current disclosures often leave key details unknown.

A related low-score pattern on large models also appears in the original CoDeC paper by Zawalski et~al.~\cite{zawalski2025detecting}. While their controlled validation spans models up to 56B, they report scores of 0--22\% for \texttt{Llama-3.1-Nemotron-Ultra-253B-v1} across evaluated benchmarks, and Qwen2.5 scores on GSM8K's training split drop from 99\% at 1.5B to 45\% at 72B. Zawalski et~al.\ interpret those lower scores as larger models relying more on generalization than memorization even when training overlap exists. In our evaluation, CoDeC weakens on the evaluated non-Pythia models, and fully separating memorization reliance from training-data exposure will require controlled future studies on models pretrained or post-trained with explicitly known included and excluded data, paired with execution-level inspection rather than bare pass@1 scores alone.

\section{Threats to Validity}\label{sec:threats}

\noindent\textbf{Construct validity.}
Dynamic opcode entropy and JSD provide a useful runtime proxy for execution behavior, but they remain a limited view rather than a direct account of a program's underlying algorithm or control flow. A more direct way of characterizing the generated solution and algorithmic strategy would strengthen this analysis. Pairing runtime opcode profiles with executed instruction counts and targeted code inspection helps narrow that gap while keeping runtime similarity distinct from complete algorithmic identity. A second construct limitation is that representational load is not systematically quantified or increased gradually across our experiments. We evaluate three invertible transform families (affine, base-16, and cubic), and our observations are scoped to those specific contracts rather than a continuous measure of load.

\noindent\textbf{Internal validity.}
Actual training-data exposure is unknown for most evaluated models, including for established public benchmarks such as MBPP, because model cards rarely disclose full pretraining corpora. For the same reason, the \emph{Seen} labels in our CoDeC probe are documented for Pythia but remain probable rather than verified for the other model families. Training duration and training stage also vary across models and are not fully disclosed. Controlled studies of grokking on small algorithmic tasks~\cite{power2022grokking, nanda2023progress, liu2022towards} show that generalization can emerge well after training examples are fit, illustrating why training stage matters without implying that grokking occurred in our evaluated models. Finally, automated checks verified test extraction and exact round-trip serialization on every retained record, while human review covered our source-level failure audit rather than an exhaustive manual check of the full transformed dataset.

\noindent\textbf{External validity.}
Our findings are scoped to Python, three self-contained algorithmic benchmarks, and the validated invertible numeric domains defined in Section~\ref{sec:iso_protocol}. Whether the same narrow-channel behavior transfers to other languages or non-numeric representations (such as string-formatting contracts, structured data layouts, or project-local API conventions) is untested, because each new domain requires its own invertible encoding and validated acceptance relation. Across our panel, the open-weight models are dense transformers, Google documents Gemini-2.0-Flash~\cite{google2025gemini20card} and Gemini-2.5-Flash~\cite{geminiteam2025gemini25} as sparse MoE models with undisclosed parameter counts, and GPT-4o and GPT-4o-mini have undisclosed architectures. Architecture therefore remains confounded with model family, capacity, and post-training, leaving controlled within-family dense-versus-MoE comparisons outside the scope of this study.

\section{Conclusion}\label{sec:conclusion}

We do not claim that memorization is absent from modern code LLMs. Rather, our experiments show that widely used diagnostics behave inconsistently across scales and architectures and are easy to misread when treated as bare pass/fail readouts. Input-side synonym sensitivity varies sharply across scale, model family, and dense versus sparse architectures, and inspected synonym failures stem from multiple causes beyond recall. Generation-side likelihood probing via CoDeC weakens on our evaluated non-Pythia models, pointing to the need for controlled future evaluations on models pretrained or post-trained with explicitly known training exposure. Wrapping Python tasks in invertible numerical I/O transformations lowers pass@1 across every evaluated model, often steeply. Yet runtime profiling on passing solutions and targeted inspection of failing programs show that steep pass-rate drops can coexist with stable core execution and interface-boundary errors rather than wholesale recall collapse.

Our core practical takeaway for software engineering evaluations is to treat a bare pass@$k$ drop as a starting point for diagnosis rather than a memorization finding. Evaluations should account for the interface difficulty added by the probe and inspect program behavior alongside binary scores. In real software engineering, prompts are rarely fixed, and requirements and interface constraints shift on the fly as work unfolds. How well a model handles this added representational load is therefore worth weighing alongside fixed-benchmark scores when choosing a model in practice.

\backmatter

\section*{Declarations}

\noindent\textbf{Funding.} This research was funded by the Luxembourg National Research Fund (FNR) in collaboration with the University of Luxembourg. % add your FNR grant/reference number here

\noindent\textbf{Competing interests.} The authors have no competing interests to declare that are relevant to the content of this article.

\noindent\textbf{Data availability.} The dataset generated and analysed in this study is openly available in Zenodo at \url{https://doi.org/10.5281/zenodo.24636389}.

\noindent\textbf{Code availability.} The code is openly available at \url{https://github.com/pkrajput/isomorphic_prompts}.

\noindent\textbf{Author contributions.} Prateek Kumar Rajput framed the methodology and wrote the manuscript. Alberick Euraste Djir\'e and Abdoul Aziz Bonkoungou helped run the experiments. Xunzhu Tang and El Hacen Diallo helped write the manuscript. Yewei Song and Iyiola Emmanuel Olatunji contributed to reviewing and framing the manuscript. Jacques Klein and Tegawend\'e F. Bissyand\'e served as project advisors and principal investigators. All authors read and approved the final manuscript.


\end{document}